\documentclass[11pt]{article}

\usepackage[a4paper,left=1.25in,right=1.25in,top=1.3in,bottom=1.35in,headsep=14pt,headheight=12pt,hoffset=0pt,voffset=0pt]{geometry}
\usepackage{natbib}
\usepackage{graphicx}
\usepackage{amsmath,amssymb,amsfonts}
\usepackage{amsthm}
\usepackage{mathtools}
\usepackage{mathrsfs}
\usepackage{bbm}
\RequirePackage[
    colorlinks,
    citecolor=blue,
    linkcolor=blue,
    urlcolor=blue,
    pagebackref
]{hyperref}
\usepackage{rotating}
\usepackage{booktabs}
\usepackage{multirow}
\usepackage{float}
\usepackage{threeparttable}
\usepackage{tabularx}
\usepackage{array}

\usepackage{tikz}
\usetikzlibrary{calc,arrows.meta,trees}
\usepackage{forest}

\usepackage{subcaption}
\usepackage{xcolor}
\usepackage{colortbl}
\usepackage{float}

\usepackage[section]{placeins}

\newcolumntype{C}{>{\centering\arraybackslash}X}

\renewcommand{\arraystretch}{1.1}

\theoremstyle{plain}
\newtheorem{theorem}{Theorem}[section]
\newtheorem{lemma}{Lemma}[section]

\newtheorem{assumption}{Assumption}[section]

\theoremstyle{definition}

\newtheorem{remark}{Remark}[section]

\newcommand{\argmin}[1]{\operatorname*{arg\,min}_{#1}}
\newcommand{\inner}[3]{\left\langle #1,#2\right\rangle_{#3}}

\newcommand{\norm}[2]{\left\lVert #1 \right\rVert_{#2}}

\begin{document}

\title{Nonparametric Identification and Estimation of Demand Price Elasticities under Endogeneity\thanks{I gratefully acknowledge financial support from the Spanish State Research Agency (AEI) through the FPI doctoral fellowship (grant reference PID2024-162138NB-I00).}}
\author{Javier Fuertes-Pina\\
Department of Economics, Universidad Carlos III de Madrid\\
\href{mailto:jfuertes@eco.uc3m.es}{jfuertes@eco.uc3m.es}}
\date{}
\maketitle

\begin{abstract}
This paper identifies and estimates conditional average structural elasticities in nonseparable triangular systems with endogenous regressors. Unlike elasticities of conditional mean demand, these objects capture average behavioral responsiveness. Identification accommodates multiple endogenous regressors and multidimensional unobserved heterogeneity without imposing demand-index restrictions, reduced-form monotonicity, or an ordering of endogenous regressors. Instead, a control-function restriction on the price-generating process identifies the entire elasticity matrix from derivatives of observable conditional expectations without recovering the underlying demand system. For estimation, I develop a sparse multi-output deep neural network approach and derive non-asymptotic convergence rates under suitable network and first-stage conditions. Monte Carlo experiments assess the estimator across alternative demand systems, and an application to Dominick's Finer Foods scanner data illustrates heterogeneity in own- and cross-price elasticities.
\end{abstract}


\section{Introduction}
    Elasticities are one of the most important statistics in economic analysis. They give us a measure of the responsiveness of some economic outcome with respect to other variables. For instance, price elasticities of demand provide information on substitution patterns across products, firms' pricing incentives, and the extent of market power, with important implications for competition policy and regulation. Beyond these examples, elasticities play a key role in many other areas of economics, including intergenerational mobility, intertemporal substitution, income responses, trade flows, commuting behavior, and numerous other margins of adjustment. Estimating these elasticities is complicated by the fact that prices are endogenous: firms set them in response to demand conditions that the researcher does not observe, so the derivative of observed demand with respect to price does not in general recover the elasticity. The usual log-log regression specification does not account for nonlinearities in the elasticity. In order to account for this, researchers may use some structural model in order to obtain these elasticities. The problem with these methodologies is that they require prior knowledge about the true underlying process, \textit{i.e.}, the true distribution of the data or some functional form of the process. Misspecification of one of these aspects can lead to severe biases. Therefore, a nonparametric approach is desirable. 

In all these examples, elasticities may be seen as a latent random  variable, $\epsilon(w)$, which depends on some underlying characteristics, $w$, which may or may not be observable by the researcher (\textit{e.g.} other competitors' prices, income level in the area, demand shocks$\ldots$). Throughout the paper I will use the price-elasticity of demand as my main example. The aim of this paper is to nonparametrically identify and estimate the conditional mean of this elasticity, \textit{i.e.} 
\[
\mathbb{E}\left[\epsilon(w)\mid X,P\right]=\mathbb{E}\left[\frac{\partial \log(s(w))}{\partial \log(p)}\Big | X,P\right]
\]
This object differs in general from the elasticity of conditional expected demand; when prices are exogenous,
\[
\mathbb{E}\left[\epsilon(w)\frac{s(w)}{\mathbb{E}\left[s(w)\mid X,P\right]}\Big| X,P\right],
\]
which weights heterogeneous elasticities by the level of demand \citep[see][]{mitnik2020intergenerational,munroe2026heterogeneous}.

I focus on the first object because it captures heterogeneity in behavioral responsiveness directly and shows
how the average elasticity varies with observable characteristics: it answers \textit{how elastic demand is, on
average, for a given type}, rather than \textit{how elastic aggregate demand is}.  Identification of the second object is more straightforward and follows from analogous arguments from the ones shown in this paper. Throughout, I use the terms
price elasticity of demand, price elasticity and elasticity interchangeably.

This paper makes two contributions. First, I show that the full matrix of conditional average elasticities is identified for every market in the support of the observables from derivatives of observable conditional expectations using market level data. The demand function is left nonparametric: I impose neither additive separability nor an index structure, and I allow for a vector of endogenous prices and multidimensional demand unobservables, without monotonicity or an ordering of the endogenous variables. Identification instead rests on a control-function restriction on the price-generating process.  

Second, I build on the sparse deep neural network framework of \citet{wu2024sparse} to estimate elasticities, extending their gradient convergence analysis by deriving non-asymptotic rates for multi-output networks under $\beta$-mixing dependence. When the conditional expectation of log demand belongs to the sparse network class, the number of products is fixed, and the instruments shift prices strongly enough for the first stage to be well conditioned and estimated at a sufficient rate, Theorem~\ref{thm: rate elast} shows that the elasticities converge at rate $M^{-1/8}$ in the number of markets, up to logarithmic factors, with independent markets; the same rate holds up to a $(\log M)^{1/\gamma}$ factor under stretched-exponential $\beta$-mixing, and a slower polynomial rate under polynomial mixing. Under these conditions I also show that the input dimension enters the rates only logarithmically. 

An option to identify this matrix of elasticities is to look to the literature on nonparametric identification of derivatives. \citet{newey1999nonparametric} consider a triangular simultaneous-equations model in which the structural equation is additively separable in the unobservables. \citet{wang2024scalable} follow \citet{newey1999nonparametric} to estimate price responses nonparametrically. Similarly, \citet{chen2023efficient} estimate weighted average derivatives of a Nonparametric Instrumental Variable (NPIV) function, where demand is additively separable in the unobservable. Additive separability of the unobservable in the demand equation is not generally implied by standard discrete-choice models, in which unobserved preference heterogeneity typically enters demand nonseparably. Additionally, their approach can only target the elasticity of conditional average demand. 

The paper by \citet{altonji2005cross} gives an identification result for an average derivative in nonadditive models, but this requires estimating both the derivative of a conditional expectation and a density. For the density estimator, they propose a kernel estimator whose rate is sensitive to the curse of dimensionality. Other approaches, such as \citet{chesher2001quantile,chesher2003identification,hoderlein2009identification,hoderlein2007identification}, recover local-average structural derivatives using derivatives of conditional quantile functions and propose estimation via local-polynomial (quantile) methods, which require smoothing choices and can again suffer from the curse of dimensionality. \citet{hoderlein2009identification} considers the case of a scalar endogenous variable but does not address the case of a vector, as in the present paper. \citet{chesher2001quantile,chesher2003identification} do allow for a vector of endogenous regressors, but they require a specific ordering in the vein of the Rosenblatt transformation. This is not economically plausible in the setting of my application where all the prices are set at the same time without a natural economic ordering.

\citet{imbens2009identification} propose a control-function approach in a triangular system with a scalar endogenous variable and multidimensional unobserved components to identify the structural model and, therefore, average derivatives. To obtain the control function, they impose monotonicity of the reduced form in a scalar disturbance. In addition, they require a full-support condition on the distribution of the control function to identify the Average and Quantile Structural Functions. As in \citet{altonji2005cross} and \citet{florens2008identification}, targeting a derivative conditional on the control avoids this condition; what I need instead is that the instruments vary locally while prices are held fixed. The price I pay is in the price equation: instruments do not affect the loadings of the price distribution.

The paper by \citet{chernozhukov2015nonparametric} is able to recover quantiles of average derivatives of nonadditive functions in panel data. Their identification argument applies to a subpopulation of ``stayers'': individuals whose covariates remain unchanged over at least two periods. The unpublished paper by \citet{hoderlein2014nonparametric} studies the identification of conditional average elasticities in models that are nonadditive in the unobservables, following \citet{chernozhukov2015nonparametric}. A limitation of this approach is that ``stayers'' may be scarce in many empirical applications, substantially limiting the size and representativeness of the identified subpopulation. 

A different approach is to identify the full differentiated-products demand system, which in turn permits the recovery of market-specific price elasticities, $\epsilon(w)$, rather than just their conditional expectation, $\mathbb{E}[\epsilon(w)\mid X,P]$. \citet{berry2014identification} establish nonparametric identification of differentiated-products demand using market-level data, under index restrictions on how covariates and unobservables enter utility, invertibility, and completeness conditions. \citet{berry2024nonparametric} extend the identification analysis to settings where consumer-level microdata are available. By exploiting variation in consumer characteristics and choices within markets, they obtain additional identifying variation that allows them to establish identification of price elasticities and other features of demand when nonprice product characteristics are endogenous and not instrumented. Their approach therefore relaxes some of the requirements associated with identification from market-level data, but relies on observing consumer-level choices and characteristics. \citet{borusyak2026nonparametric} identify price counterfactuals under more flexible index restrictions following the setting by \citet{berry2014identification}, replacing completeness with a faithfulness condition, without identifying the full demand system. In a demand context imposing index restrictions imply restricting the latent utility of individuals. Finally, these approaches also restrict the market-level unobservable to one scalar per product. As discussed by \citet{hoderlein2009identification} unobserved heterogeneity might not admit a scalar representation since it reflects differences in preferences.

\citet{compiani2022market} uses the model in \citet{berry2014identification} to obtain the whole demand system and then estimate the matrix of elasticities. Under the linear index restriction of \citet{berry2014identification}, the inverse demand function satisfies a conditional moment restriction: the demand unobservables have mean zero given the instruments. \citet{compiani2022market} estimates this inverse demand function by NPIV using a method of sieves under certain restrictions to reduce the dimensionality. NPIV methods are well known to suffer from the ill-posed inverse problem (see \citet{newey2003instrumental}), which leads to unstable estimates. In Appendix~\ref{app:addmc} I report comparisons of his method with mine both when its index
restriction holds and when it is violated.

I assess the empirical performance and practical scope of my method through a set of
Monte Carlo experiments and an application to Dominick's Finer Foods (DFF) data. The Monte Carlo
designs mimic the structure of the application, a panel of stores observed over weeks with
either independent or serially dependent shocks, and cover a linear log-log model as well as
multinomial logit and nested logit demand systems. They illustrate the theoretical results and
compare the proposed estimator with standard parametric alternatives. 

I then apply the methodology to estimate the \(4\times4\) matrix of own- and cross-price elasticities for Coke, Pepsi, Royal Crown, and Dominick's private-label cola, recovering the expected sign patterns. As a benchmark, I also report elasticities obtained from a Multinomial Logit model with linear latent utility and examine the entry-by-entry differences between the two sets of estimates. Although formal inference for these differences is beyond the scope of the paper\footnote{ Even though the paper does not provide a boostrap validity result it provides simulation evidence of correct coverage in Appendix~\ref{app:addmc}.},
I provide a descriptive measure of their sampling variability based on a
nonparametric bootstrap that resamples stores with replacement (keeping all weeks
of each sampled store) and re-estimates both models on each resample. Specifically,
I report the 2.5th and 97.5th percentiles of the bootstrap distribution of each
estimated difference; these ranges should be interpreted as descriptive summaries of bootstrap variability rather than as confidence intervals or formal hypothesis tests. Zero lies outside these ranges for 11 of the 16 elasticity differences, indicating that, under this descriptive comparison, the differences between the two specifications are often large relative to the variability captured by the bootstrap procedure. Finally, I illustrate the forms of heterogeneity analysis enabled by the proposed method by examining how own-price elasticities vary with the local share of college graduates and how average elasticities evolve over time as the distribution of the covariates entering the conditional expected elasticity changes.

The remainder of the paper is structured as follows: Section  \ref{The Model} outlines the model and the critical assumptions underlying elasticity identification and provides the identification result. Section \ref{estimation} presents the estimation strategy, and provides the convergence rates for the elasticity estimation under different types of dependence structure in the data. Section \ref{MC} discusses the outcomes derived from the Monte Carlo simulation analysis. Section \ref{App} applies the method to the DFF dataset in the context of price-elasticities for Coke, Pepsi, Royal Crown and Dominick's cola brand soft drinks. Section \ref{Conclusions} concludes.

\section{Nonparametric Identification of Elasticities}\label{The Model}

\subsection{Notation}
Throughout, arguments are ordered as $(x,z,p)$.
Bold symbols denote market-level vectors, e.g.\ $\mathbf P_m=(P_{1m},\ldots,P_{Jm})^\top$;
the market subscript $m$ is dropped when no confusion arises.
For $f:\mathbb R^{K}\to\mathbb R^{J}$, and a subvector $v$ of its arguments of dimension $d_v$, $\partial_vf$ denotes the $d_v\times J$ matrix with $(k,j)$ entry $\partial f_j/\partial v_k$.
I write $\operatorname{diag}(\mathbf p)$ for the $J\times J$ diagonal matrix with $\mathbf p$ on the diagonal.

\subsection{The model}

This section introduces the econometric model in order to provide a nonparametric identification  result for the matrix of elasticities. For expositional purposes I will assume we are interested in the matrix of price elasticities of $J$ products. Of course this could be extended to any kind of elasticity.

The researcher observes the quantities purchased ($S_{j,m}$), some exogenous characteristics of the product, represented by the $D_x\times 1$ vector $X_{j,m}=(X_{j,m,1},\ldots, X_{j,m,D_x})^\top$, and the prices ($P_{j,m}$) for each of the ${J}$ products in each of the ${M}$ markets. There are some characteristics relevant for the agents that the researcher cannot observe, $\xi_{jm}$.

Define the market-level vectors
\[
\mathbf{P}_m=(P_{1m},\ldots,P_{Jm}),
\qquad
\mathbf{X}_m=(X_{1m}^\top,\ldots,X_{Jm}^\top),
\qquad
\boldsymbol{\xi}_m=(\xi_{1m},\ldots,\xi_{Jm}).
\]
For all $j$ and $m$ the underlying relationship between sales and prices is the following:
\begin{equation}\label{eq:struct_demand}
    S_{jm}=\phi_j(\mathbf{X}_m,\mathbf{P_m},\boldsymbol{\xi}_m),
    \qquad
    \mathbb{E}[\xi_{jm}\mid \mathbf{P}_m]\neq 0,
\end{equation}
where $\phi_j(\cdot)$ is the nonparametric demand function for product $j$.

To solve the endogeneity problem, the researcher has a set of instruments. For each $P_{jm}$ we have a vector of dimension $D_{z_j}\times 1$, $Z_{jm}$ (e.g.\ cost shifters), so the full instrument vector $\mathbf Z_m$ has dimension $D_z=\sum_{j=1}^J D_{z_j}$. The relationship between prices and instruments is represented by:
\begin{equation}
    P_{jm}= \Pi_j(\mathbf{X}_m,\mathbf{Z_m},\boldsymbol{\eta}_m),
\end{equation}
where $\boldsymbol{\eta_m}$ is the vector of unobserved price shocks. Now one can always find a random  variable $V_{jm}$ such that
\begin{align}\label{reduced form}
    P_{jm}=g_j(\mathbf{X}_m,\mathbf{Z}_m)+ V_{jm};
    \qquad
    \mathbb{E}[V_{jm}\mid \mathbf{X}_m,\mathbf{Z}_m] = 0,
\end{align}
where $g_j(\mathbf{X}_m,\mathbf{Z}_m)=\mathbb{E}\left[P_{jm}\mid \mathbf{X}_m,\mathbf{Z}_m\right]$.

The target statistic I want to identify is the conditional expectation of the elasticity. For a fixed product $j$ and price coordinate $k$, define the elasticity as
\[
\epsilon_{jk}(X,P,\xi)
=
\frac{\partial \phi_j(\mathbf{X},\mathbf{P},\boldsymbol{\xi})}{\partial P_k}
\cdot
\frac{P_k}{\phi_j(\mathbf{X},\mathbf{P},\boldsymbol{\xi})},
\]
and define the conditional expected elasticity as
\begin{align}\label{eq:target_beta}
    \tilde \epsilon_{jk}(x,z,p)
    =
    \mathbb{E}
    \Bigl[
        \epsilon_{jk}(X,P,\xi)
        \,\bigm|\,
        X=x,\; Z=z,\; P=p
    \Bigr].
\end{align}

\begin{assumption}[Control-function sufficiency]
\label{ass:endog_struct}
There exists a measurable function \(v\) such that
\[
    \mathbf V_m = v(\mathbf X_m,\mathbf Z_m,\mathbf P_m)
\]
and, conditional on \((\mathbf X_m,\mathbf V_m)\), prices and instruments contain no
additional information about the structural demand unobservable:
\[
    \boldsymbol{\xi}_m \perp (\mathbf Z_m,\mathbf P_m) \mid (\mathbf X_m,\mathbf V_m).
\]
Equivalently,
\[
    f_{\boldsymbol{\xi}\mid \mathbf X,\mathbf Z,\mathbf P}(\xi\mid x,z,p)
    =
    f_{\boldsymbol{\xi}\mid \mathbf X,\mathbf V}\bigl(\xi\mid x,v(x,z,p)\bigr).
\]
\end{assumption}

A primitive sufficient condition for
Assumption~\ref{ass:endog_struct} is the additively separable reduced-form price
system
\[
 \boldsymbol{\Pi}(\mathbf{X_m},\mathbf{Z_m},\boldsymbol{\eta_m})
    =
    \boldsymbol{\Pi}_1(\mathbf X_m,\mathbf Z_m)
    +
    \boldsymbol{\Pi_2}(\mathbf X_m,\boldsymbol{\eta}_m),
\]
where
\[
    (\boldsymbol{\xi}_m,\boldsymbol{\eta}_m)
    \perp
    \mathbf Z_m
    \mid
    \mathbf X_m.
\]

Under these conditions,
\[
    \mathbb E[\mathbf P_m\mid\mathbf X_m,\mathbf Z_m]
    =
    \boldsymbol{\Pi}_1(\mathbf X_m,\mathbf Z_m) +\boldsymbol\mu(\mathbf{X_m}),
\]
where $\boldsymbol\mu(\mathbf{X_m})=\mathbb{E}\left[\boldsymbol{\Pi_2}(\mathbf{X_m}, \boldsymbol{\eta_m})\mid \mathbf{X_m}\right]$ and hence the reduced-form residual
\begin{align}\label{eq: control function}
    \mathbf V_m
    :=
    \mathbf P_m
    -
    \mathbb E[\mathbf P_m\mid\mathbf X_m,\mathbf Z_m]
    =
    \boldsymbol \Pi_2(\mathbf{X_m},\boldsymbol{\eta_m})-\boldsymbol\mu(\mathbf{X_m})
\end{align}
Then it follows that
\[
\begin{aligned}
    f_{\boldsymbol{\xi}\mid\mathbf X,\mathbf Z,\mathbf P}
    (\xi\mid x,z,p)
    &=
    f_{\boldsymbol{\xi}\mid\mathbf{X},\mathbf Z,\mathbf{V}}
    (\xi\mid x,z,v) \\
    &=
    f_{\boldsymbol{\xi}\mid\mathbf X,\mathbf V}
    (\xi\mid x,v).
\end{aligned}
\]

Therefore, the additively separable reduced-form price system provides a sufficient condition for the existence of a control function, as established by Proposition 1 of \citet{kasy2011identification}. In particular, the reduced-form residual vector depends only on the unobserved determinants of prices and the exogenous characteristics, but not on the instruments. Consequently, under conditional instrument exogeneity, the residual vector satisfies the control-function sufficiency condition. Importantly, this result does not require invertibility of the price equation in the primitive unobserved heterogeneity or restrictions on the functional form of structural demand. Assumption \ref{ass:endog_struct} can therefore be replaced by the following primitive condition:
\begingroup
\renewcommand{\theassumption}{2.1'}
\begin{assumption}[additively separable price system]
\addtocounter{assumption}{-1}
\label{ass:price add}

The instruments do not interact with supply shocks in the price equations,
\[
 \boldsymbol{\Pi}(\mathbf{X_m},\mathbf{Z_m},\boldsymbol{\eta_m})
    =
    \boldsymbol{\Pi}_1(\mathbf X_m,\mathbf Z_m)
    +
    \boldsymbol{\Pi_2}(\mathbf X_m,\boldsymbol{\eta}_m),
\]
and 
\[
    (\boldsymbol{\xi}_m,\boldsymbol{\eta}_m)
    \perp
    \mathbf Z_m
    \mid
    \mathbf X_m.
\]
\end{assumption}
\endgroup

The economically substantive restriction is that, conditional on
\(\mathbf X_m\), instruments may shift the location of the price
distribution through
\(\boldsymbol{\Pi}_1(\mathbf X_m,\mathbf Z_m)\), but they do not alter
the loading of latent pricing shocks on prices. The specification
nevertheless permits several latent shocks, including common shocks
that affect multiple prices, and it does not impose monotonicity on the shocks.

\begin{remark}[Location-scale price equations]\label{rem:location_scale}
The additive structure in Assumption~\ref{ass:price add} can be relaxed to allow the instruments
to affect the dispersion of prices as well as their location. Suppose that, for each product $j$,
\[
    P_{jm}
    =
    \Pi_{1j}(\mathbf X_m,\mathbf Z_m)
    +
    \sigma_j(\mathbf X_m,\mathbf Z_m)\,\Pi_{2j}(\mathbf X_m,\boldsymbol\eta_m),
    \qquad
    \sigma_j(\mathbf X_m,\mathbf Z_m)>0,
\]
with $(\boldsymbol\xi_m,\boldsymbol\eta_m)\perp\mathbf Z_m\mid\mathbf X_m$ as before. Then the
standardized residual
\[
    V_{jm}
    =
    \frac{P_{jm}-\mathbb E[P_{jm}\mid\mathbf X_m,\mathbf Z_m]}{\sigma_j(\mathbf X_m,\mathbf Z_m)}
\]
depends only on $(\mathbf X_m,\boldsymbol\eta_m)$, so $\mathbf V_m$ is a valid control function
in the sense of Assumption~\ref{ass:endog_struct}. Since rescaling $V_{jm}$ by a function of
$\mathbf X_m$ does not affect the conditioning, $\sigma_j$ can be normalized to the conditional
standard deviation of $P_{jm}$ given $(\mathbf X_m,\mathbf Z_m)$, which is identified. The
identification argument of Theorem~\ref{thm:Id_beta} goes through with
$v(\mathbf x,\mathbf z,\mathbf p)=\operatorname{diag}(\sigma(\mathbf x,\mathbf z))^{-1}
(\mathbf p-g(\mathbf x,\mathbf z))$, where now
$\partial_{\mathbf p}v=\operatorname{diag}(\sigma(\mathbf x,\mathbf z))^{-1}$ and
$\partial_{\mathbf z}v$ depends on $\mathbf p$; the rank condition must then hold for
$\partial_{\mathbf z}v(\mathbf x,\mathbf z,\mathbf p)$ at every point of the support. The scale
must be product-specific: with a general matrix of loadings, $\sigma$ is identified from the
conditional covariance of prices only up to a rotation that may depend on $\mathbf Z_m$, which
does not deliver a valid control function. Estimation requires, in addition, an estimator of
$\sigma$ and of its gradient with respect to $\mathbf z$. Heteroskedasticity-based control
functions of this type have been used in other settings; see, e.g., \citet{KLEIN2010154}.
\end{remark}

This construction differs from \citet{imbens2009identification},
who consider a scalar endogenous variable and obtain a scalar
control function from monotonicity of the reduced form in a scalar disturbance.
Here, the endogenous variable and the control are vectors, and the
control function is obtained from an additively separable reduced-form system. This is the reduced-form residual used by \citet{blundell2003endogeneity}; the difference is that I never plug it into the demand equation, since the correction in Theorem~\ref{thm:Id_beta} depends only on $\partial_{\mathbf z}h$ and $\partial_{\mathbf z}g$.
Unlike a Rosenblatt-transform construction as in \citet{chesher2001quantile,chesher2003identification}, the proposed control does
not require specifying a sequential ordering of prices and estimating
a sequence of conditional distribution functions. This simplification
is obtained at the cost of the additively separable unobservables restriction on
the price reduced form.

\begin{assumption}[Rank condition]\label{ass:rank}
$D_z\ge J$, and the $D_z\times J$ matrix $\partial_{\mathbf z} g(\mathbf x,\mathbf z)$
has full column rank $J$ for all $(\mathbf x,\mathbf z)$ in the support of
$(\mathbf X_m,\mathbf Z_m)$.
\end{assumption}

\begin{assumption}[Differentiability]\label{ass: diff}
The functions $\phi_j(\cdot)$\footnote{This condition is satisfied by most demand systems used in practice, which are typically infinitely differentiable.} and $g_j(\cdot)$ are once continuously differentiable with respect to all of their arguments. In addition, the conditional density $f_{\xi\mid X,V}(\cdot\mid x,v)$ is differentiable in $v$ and derivatives can be passed under the integral sign.
\end{assumption}

Now, define the population regression function
\[
    h_j(\mathbf x,\mathbf z,\mathbf p)
    :=
    \mathbb{E}\left[\log S_{jm}\mid \mathbf X_m=\mathbf x,\;\mathbf Z_m=\mathbf z,\;\mathbf P_m=\mathbf p\right].
\]
Working with log demand is what allows the conditional expectation of elasticities to be identified exactly in a fully nonadditive specification. It does, however, require the following assumption.
\begin{assumption}[Positivity and regularity] \label{ass:positivity} 
For every \(j\) and for almost every \((x,p,\xi)\) on the relevant support, 
\[ \phi_j(x,p,\xi)>0. \] 
Moreover, \(\log\phi_j(x,p,\xi)\) is integrable, \(\phi_j(x,p,\xi)\) is differentiable with respect to \(p\), and its logarithmic derivatives satisfy conditions sufficient to interchange differentiation and conditional expectation. 
\end{assumption} 

Positivity is required because the identification argument uses \(\log S_{jm}\). It is satisfied by standard full-support random-utility models, including the multinomial logit model with finite utilities, but it excludes models that permit structural zero choice probabilities. Under these assumptions, the target parameter is identified.

\begin{theorem}\label{thm:Id_beta}
Under Assumptions~\ref{ass:price add}, \ref{ass:rank}, \ref{ass: diff} and \ref{ass:positivity},
the $J\times J$ matrix of conditional own- and cross-price elasticities,
with $(j,k)$ entry $\tilde\epsilon_{jk}(\mathbf x,\mathbf z,\mathbf p)$, is identified and given by
\begin{equation}\label{eq:id_formula}
\tilde{\boldsymbol\epsilon}(\mathbf x,\mathbf z,\mathbf p)
=
\Bigl(\partial_{\mathbf p} h(\mathbf x,\mathbf z,\mathbf p)^\top
+\partial_{\mathbf z} h(\mathbf x,\mathbf z,\mathbf p)^\top\,
\partial_{\mathbf z} g(\mathbf x,\mathbf z)\,
Q(\mathbf x,\mathbf z)^{-1}\Bigr)
\operatorname{diag}(\mathbf p),
\end{equation}
where $Q(\mathbf x,\mathbf z)$ is the $J\times J$ matrix
\[
Q(\mathbf x,\mathbf z)
=
\partial_{\mathbf z} g(\mathbf x,\mathbf z)^{\top}\,
\partial_{\mathbf z} g(\mathbf x,\mathbf z).
\]
Consequently, the average elasticity matrix
\[
\overline{\boldsymbol\epsilon}
=\mathbb E\bigl[\tilde{\boldsymbol\epsilon}(\mathbf X_m,\mathbf Z_m,\mathbf P_m)\bigr]
=\mathbb E\bigl[\boldsymbol\epsilon(\mathbf X_m,\mathbf P_m,\boldsymbol\xi_m)\bigr]
\]
is also identified.
\end{theorem}

\begin{proof}
    See Appendix \ref{Proofs}.
\end{proof}

Notice that the identification formula depends on functions whose arguments are observable by the researcher. These functions can be estimated using nonparametric methods, but I additionally need to estimate the gradient of these functions with respect to prices and instruments.

Relative to existing approaches, my framework identifies the average elasticity without imposing functional-form restrictions on the demand function. It also identifies the conditional expectation of individual elasticities given observables, thereby allowing researchers to examine how elasticity heterogeneity varies systematically with observed characteristics.

\section{Estimation of Elasticities} \label{estimation}

This section justifies the nonparametric method used to recover demand elasticities.  Not every machine learner can be used to estimate these elasticities. As discussed previously, the structural function can be nonlinear, nonadditive and additionally I would like the method to be flexible enough to accommodate a large number of covariates. Furthermore, my objective is to estimate the gradients of the function
$h_j(x,z,p)$ and not the function itself. For these reasons, I use deep neural networks (DNNs) as the nonparametric method for estimating the elasticities.

\subsection{Notation}
Before turning to the estimator, I fix some notation used in the remainder of the paper.
I write $W=(X,Z,P)$ for the $d$-dimensional vector of inputs, $\mathcal W\subset\mathbb R^d$
for its support and $p_W$ for its density. When I need to distinguish the true value of a
function from its estimate, I use a subscript $0$ for the former and a hat for the latter,
so that, for instance, $h_0$ is the true conditional expectation of log demand and
$\widehat h$ its neural-network estimate.

For a vector $u\in\mathbb R^d$ I use the usual norms $\norm{u}{1}=\sum_i|u_i|$,
$\norm{u}{2}=(\sum_i u_i^2)^{1/2}$ and $\norm{u}{\infty}=\max_i|u_i|$. For matrices I need
three norms: the entrywise $\ell_1$-norm $\norm{A}{1,1}=\sum_{i,k}|A_{ik}|$, the Frobenius
norm $\norm{A}{F}=\sqrt{\sum_{i}\sum_k A_{ik}^2}$, and the operator norm $\norm{A}{op}=\sup_{v\ne 0}\norm{Av}{2}/\norm{v}{2}$, given by the largest singular value
of $A$. The size of a network is measured through the entrywise $\ell_1$-norm of all its
weights, $\norm{\Theta}{1}=\sum_{l=1}^L\norm{\theta_l}{1,1}$. I denote elementwise
multiplication by $\odot$, and by $\operatorname{diag}(p)$ the diagonal matrix with the
price vector $p$ on its diagonal.

Since elasticities are built from derivatives, I am careful about how they are arranged.
For a function $f:\mathbb R^d\to\mathbb R^J$ and a subvector $v$ of its arguments of
dimension $d_v$, I write $\partial_v f$ for the $d_v\times J$ matrix whose $(k,j)$ entry is
$\partial f_j/\partial v_k$. This is the transpose of the usual Jacobian, but it is the
convention used throughout the paper, including Theorem~\ref{thm:Id_beta}, and I refer to
it simply as the Jacobian. The Laplacian of $f$, applied to each component, is denoted
$\Delta f$.

Distances between functions are measured with respect to the distribution of the inputs.
For two functions $f,g:\mathcal W\to\mathbb R^J$ I define
\[
    \inner{f}{g}{L^2}=\int_{\mathcal W} f(w)^\top g(w)\,p_W(w)\,dw,
    \qquad
    \norm{f}{L^2}^2=\inner{f}{f}{L^2},
\]
and $\norm{f}{L^\infty}=\sup_{w\in\mathcal W}\norm{f(w)}{\infty}$. The same definitions
extend to matrix-valued functions such as Jacobians by replacing the Euclidean norm with the
Frobenius norm in the $L^2$ case, $\norm{F}{L^2}^2=\int_{\mathcal W}\norm{F(w)}{F}^2\,p_W(w)\,dw$,
and the sup-norm with the operator norm in the $L^\infty$ case,
$\norm{F}{L^\infty}=\sup_{w\in\mathcal W}\norm{F(w)}{op}$.

Finally, for two positive sequences I write $a_n\asymp b_n$ when their ratio is bounded
above and away from zero, and I use $\widetilde{\mathcal O}(\cdot)$ to denote the usual
order of magnitude up to factors that are logarithmic in the sample size and in the
number of network parameters $d_\Theta$.

\subsection{Consistency of the elasticity estimation}\label{Consistency of the elasticity estimation}
My results build on \citet{wu2024sparse}, who derive convergence rates both for the network and for its gradient. As shown in Theorem~\ref{thm:Id_beta}, the conditional elasticity matrix is identified
from three nuisance functions (for simplicity I omit the subscript $m$):
\[
    \partial_p h(x,z,p),\qquad \partial_z h(x,z,p)\qquad\text{and}\qquad \partial_z g(x,z).
\]

I focus first on the estimation of the Jacobian of the function $h(\cdot)$.
\citet{wu2024sparse} propose a
nonparametric estimator of the partial derivatives with respect to the
inputs. Under certain conditions, they first establish model convergence
for an $\ell_1$-norm-constrained sparse DNN and then establish convergence
of its partial derivatives.

Their results are derived for a DNN with a single output. Here, I extend
the argument to a $J$-output DNN using
\[
    \|\partial_v f\|_F^2
    =
    \sum_{j=1}^J
    \|\partial_v f^{(j)}\|_2^2.
\]
Hence, the scalar-output bounds of \citet{wu2024sparse} can be
applied componentwise and then summed over $j$.

Using a single multi-output DNN instead of $J$ single-output DNNs reduces computation time, reduces the number of parameters to be estimated, and provides a natural way of allowing the model to learn the complementarities that are typical in demand models. As a consequence of the multi-output extension, my bounds depend on the number of products, $J$, although all the algebra is based on their proof.

Consider the sparse nonparametric regression problem
\begin{align*}
    Y=h_0(W)+\zeta,
    \qquad
    \mathbb{E}\left[\zeta\mid W\right]=0,
\end{align*}
where the input predictor is $W=(X,Z,P)^\top\in\mathbb{R}^d$, the response variable is
$Y=\log(S)\in\mathbb{R}^J$, $\zeta$ represents a conditionally mean-zero random  error, and $h_0$ is the true regression function to be estimated.

The main objective is to establish convergence of the Jacobian of the unknown function, $\partial_w h_0$, using a dataset
\[
    \mathbb{D}
    =
    \{(Y_m,W_m)\}_{m=1}^M
\]
with $M$ observations. I consider the dataset to be a pooled panel, with
$M=GT$, where $G$ denotes the number of geographic markets and $T$ denotes the number of time periods, as in my application. In the case in which only geographic markets are observed, one may consider the sample to be independently and identically distributed. In that case, the results in this section correspond mainly to those in \citet{wu2024sparse}, generalized to a multi-output setting. For my application, I extend the results by imposing the following dependence condition.

\begin{assumption}[$\beta$-mixing]
\label{ass:beta-mixing}
Let
\[
    \{D_m=(W_m,Y_m)\}_{m\in\mathbb{Z}}
\]
be a strictly stationary process. Define
\[
    \mathcal F_{-\infty}^{s}
    :=
    \sigma(D_m:m\leq s),
    \qquad
    \mathcal F_{s+k}^{\infty}
    :=
    \sigma(D_m:m\geq s+k),
\]
and
\[
    \beta(k)
    :=
    \sup_{s\in\mathbb{Z}}
    \beta\left(
        \mathcal F_{-\infty}^{s},
        \mathcal F_{s+k}^{\infty}
    \right).
\]
The process is absolutely regular, that is,
\[
    \beta(k)\longrightarrow 0
    \qquad
    \text{as }k\to\infty.
\]
\end{assumption}

Assumption \ref{ass:beta-mixing} implies that the dependence between the information contained in the process up to index $s$ and the information contained in the process from index $s+k$ onward vanishes as the separation $k$ increases. Consequently, blocks of observations that are increasingly separated can be treated as approximately independent, with an approximation error controlled by the mixing coefficient $\beta(k)$.

A DNN $h_\Theta:\mathbb{R}^d\rightarrow\mathbb{R}^J$ with a fixed and
finite number of layers $L$ can be represented as
\begin{align*}
    h_{\Theta}(w)
    =\theta_L\sigma(\theta_{L-1}\ldots\sigma(\theta_1w)\ldots).
\end{align*}
Let $d_l$ denote the dimension of layer $l$, with $d_0=d$ and $d_L=J$.
Then $\theta_l\in\mathbb{R}^{d_l\times d_{l-1}}$ denotes the weight matrix
of layer $l$, and
\[
    \Theta=\{\theta_1,\ldots,\theta_L\}.
\]
I denote the total number of network parameters by
\[
    d_\Theta=\sum_{l=1}^L d_l d_{l-1}.
\]
Notice that $d\leq d_\Theta$, so the dimension of the input space enters
the complexity bound through $d_\Theta$. The nonlinear activation
function is denoted by $\sigma(\cdot)$. For the convergence rates derived in
this paper, I require the activation function to be smooth, $1$-Lipschitz,
and to satisfy $\sigma(0)=0$. Therefore, the commonly used Rectified Linear
Unit (ReLU) activation function is not suitable for partial derivative
estimation. Instead, I adopt the smooth approximation
\[
    \operatorname{softplus}(w)
    =\log(1+\exp(w))-\log(2),
\]
where $\log(2)$ is subtracted to ensure that $\sigma(0)=0$, which simplifies the algebra in the proofs.

Denote
\[
    \varTheta_r=\{\Theta:\norm{\Theta}{1}\leq r\},
\]
where $r<\infty$ is fixed, and let $\mathcal{H}_r=\{h_\Theta:\Theta\in {\varTheta}_r\}$ denote the corresponding
hypothesis class (\textit{i.e.}, the set of models the estimator can select). For the whole proof, I assume realizability, \textit{i.e.},
$h_0\in\mathcal H_r$. I estimate the true regression function via
\begin{align}
    \label{h est}
    \hat h
    \in
    \argmin{h_{\Theta}\in\mathcal H_r}
    \frac{1}{M}
    \sum_{m=1}^M     \norm{y_m-h_\Theta(w_m)}{2}^2.
\end{align}
In practice, the parameter $r$ can be chosen by hyperparameter tuning (e.g. cross-validation).

To handle dependence, I use the standard blocking technique. Partition the sample
$\{D_m\}_{m=1}^M$ into $2\mu$ consecutive blocks of length $a$, so that $M\ge 2\mu a$,
and discard any remainder. Under Assumption~\ref{ass:beta-mixing}, alternate blocks
can be coupled with independent copies at a total-variation cost of at most
$(\mu-1)\beta(a)$. I denote by $\mathcal R_\mu(\mathcal H_r)$ the Rademacher complexity
of $\mathcal H_r$ computed from $\mu$ independent blocks, so that $\mu$ plays the role
of the effective sample size. Now, let us state the assumptions necessary for the consistency results.

\begin{assumption}\label{ass: J fixed}
    The number of products is fixed, i.e. J is a fixed number that does not change with the number of markets.
\end{assumption}
Assumption \ref{ass: J fixed} does not impose that the choice set has to be small, it could be arbitrarily large but finite. In principle, this condition is stronger than needed for consistency, but it is required to derive the specific rate.
\begin{assumption}[Bounded residuals]\label{ass:bounded}
For every $h_\Theta\in\mathcal H_r$ and every $j=1,\ldots,J$,
\[
|h_\Theta^{(j)}(w)-y^{(j)}|\le b_0 \qquad\text{for all }(w,y)\in\mathcal W\times\mathcal Y.
\]
Consequently, $\|h_\Theta(w)-y\|_2\le B:=b_0\sqrt J$, and the squared loss
satisfies $\|h_\Theta(w)-y\|_2^2\le B^2$.
\end{assumption}

This assumption will make my loss function $2b_0\sqrt{J}$-Lipschitz and allow me to use the Rademacher contraction inequality for Lipschitz losses. 

\begin{assumption}[Bounded inputs]\label{ass: bounded inputs}
The input space, $\mathcal{W}$, is bounded, \textit{i.e.},
\[
\sup\{\norm{w}{\infty}:w\in\mathcal{W}\}\leq R_W.
\]
\end{assumption}

This assumption ensures that the network class is uniformly Lipschitz in its parameters, with Lipschitz constants proportional to $\norm{w}{\infty}$. With these assumptions, I can prove the convergence of the model.

\begin{lemma}[General MISE bound under absolute regularity]
\label{lemma: general radm bound}
Let $\mathbb D=\{D_m=(W_m,Y_m)\}_{m=1}^{M}$ be generated by the strictly stationary, absolutely
regular process described in Assumption~\ref{ass:beta-mixing}, and let $\widehat h$ be the
estimator in \eqref{h est}. For $j=1,\ldots,J$, let
$\mathcal H_r^{(j)}:=\{h^{(j)}:h\in\mathcal H_r\}$ denote the class of $j$-th outputs. Then,
under Assumptions~\ref{ass: J fixed} to~\ref{ass: bounded inputs}, for any block length $a$
and $\mu=\lfloor M/(2a)\rfloor$,
\begin{align}
\mathbb E_{\mathbb D}\left[\norm{\widehat h-h_0}{L^2}^2\right]
\leq
4b_0\sum_{j=1}^J\mathcal R_{\mu}\bigl(\mathcal H_r^{(j)}\bigr)
+
2B^2(\mu-1)\beta(a),
\end{align}
where $\mathcal R_{\mu}(\mathcal H_r^{(j)})$ is the Rademacher complexity of
$\mathcal H_r^{(j)}$ computed from $\mu$ independent draws of $W$.
\end{lemma}
\begin{proof}
See Appendix~\ref{Proofs 3}.
\end{proof}

Lemma \ref{lemma: general radm bound} provides the analogue of the
i.i.d. Rademacher-complexity bound under absolute regularity. In the i.i.d.
case, blocking is unnecessary and the result follows directly from the
i.i.d. argument of \citet{wu2024sparse}, generalized here to the
multi-output setting. Under temporal dependence, instead, the rate
depends on the decay of the $\beta$-mixing coefficients through the
choice of the block length $a$ and the resulting effective sample size
$\mu$.

The proof, given in Appendix~\ref{Proofs 3}, proceeds in three steps. First,
since $h_0\in\mathcal H_r$ and $\widehat h$ minimizes the empirical risk, the MISE is bounded by
the expected uniform deviation between population and empirical risk over $\mathcal H_r$.
Second, splitting the sample into odd and even blocks and applying Berbee's coupling lemma
\citep{ber1979random}, the $\mu$ odd blocks are replaced by independent copies at a cost of at
most $2B^2(\mu-1)\beta(a)$. Third, a symmetrization argument applied to the independent blocks
and the scalar contraction inequality applied to each of the $J$ outputs bound the deviation by
the Rademacher complexities of the coordinate classes $\mathcal H_r^{(j)}$ at effective sample
size $\mu$. The rates in Theorem~\ref{thm:mise-rates-dependence} then follow from choosing the
block length so that the coupling term is negligible relative to $\mu^{-1/2}$.

\begin{lemma}\label{lemma:rate_model}
Under Assumptions~\ref{ass: J fixed} to~\ref{ass: bounded inputs},
\begin{align}\label{eq: Lemma 3.2}
    \mathbb E_{\mathbb D}\left[\norm{\widehat h-h_0}{L^2}^2\right]
    \leq
    \mathfrak R_J(\mu)+2B^2(\mu-1)\beta(a),
\end{align}
where $\mathfrak R_J(n)$ denotes the multi-output extension of the DNN complexity bound of
\citet{wu2024sparse} evaluated at sample size $n$,
\begin{align}
\mathfrak R_J(n)
&:=
C_1\sqrt{\frac{2J^2L\log(d_\Theta)}{n}}\notag\\
&\quad\times\Bigg[1+\log\left(
\frac{R_W(r/L)^L}{6r\sqrt{L}\left(r/(L-1)\right)^{L-1}\sqrt{2\log(d_\Theta)/n}}
\right)\sqrt{\mathbb E\left[\norm{W}{\infty}^2\right]}\Bigg],
\end{align}
with $C_1:=96\,b_0\,r\,(r/(L-1))^{L-1}$.
\end{lemma}
\begin{proof}
See Appendix~\ref{Proofs 3}.
\end{proof}

Using Lemma \ref{lemma:rate_model} and Assumptions \ref{ass:beta-mixing} to \ref{ass: bounded inputs} I can prove the consistency of the model. However, this is not enough to show a specific rate of convergence without imposing more structure on the degree of dependence in the sample.  We now characterize the MISE rate under different levels of temporal dependence.
I consider three dependence regimes, and in each of them I define the effective sample
size $\mu_M$:
\begin{enumerate}
\item[\textnormal{(i)}] \textit{Independent observations:} $\{D_m\}_{m=1}^M$ are i.i.d., and $\mu_M:=M$.
\item[\textnormal{(ii)}] \textit{Stretched-exponential mixing:} Assumption~\ref{ass:beta-mixing}
holds with $\gamma\in(0,1]$ and $\beta(k)\le C_\beta\exp(-c_\beta k^\gamma)$. I take blocks of
length $a_M=\lceil (K\log M)^{1/\gamma}\rceil$ with $K>3/(2c_\beta)$, and
$\mu_M:=\lfloor M/(2a_M)\rfloor\asymp M/(\log M)^{1/\gamma}$.
\item[\textnormal{(iii)}] \textit{Polynomial mixing:} Assumption~\ref{ass:beta-mixing} holds with
$\beta(k)\le C_\beta k^{-q}$ for some $q>0$. I take $a_M=\lceil M^{3/(2q+3)}\rceil$, and
$\mu_M:=\lfloor M/(2a_M)\rfloor\asymp M^{2q/(2q+3)}$.
\end{enumerate}
In regimes (ii) and (iii), the block length is chosen so that the coupling term in
Lemma~\ref{lemma:rate_model} is of no larger order than $\mu_M^{-1/2}$.

\begin{theorem}[MISE rates under different dependence regimes]
\label{thm:mise-rates-dependence}
Suppose that Assumptions \ref{ass: J fixed}--\ref{ass: bounded inputs} hold and that the data
follow one of the regimes (i)--(iii). Then
\[
    \mathbb E_{\mathbb D}\left[\norm{\widehat h-h_0}{L^2}^{2}\right]
    = \widetilde{\mathcal O}\left(\mu_M^{-1/2}\right),
\]
where
\[
    \mu_M=M \ \text{in (i)},\qquad
    \mu_M\asymp \frac{M}{(\log M)^{1/\gamma}} \ \text{in (ii)},\qquad
    \mu_M\asymp M^{\frac{2q}{2q+3}} \ \text{in (iii)}.
\]
\end{theorem}

\begin{proof}
See Appendix~\ref{Proofs 3}.
\end{proof}

This theorem shows the different rates of convergence for different levels of sample dependency. In the i.i.d.\ case the rate is $\widetilde{\mathcal O}(M^{-1/2})$. Under stretched-exponential mixing, the rate coincides with the i.i.d. rate up to the logarithmic factor $(\log M)^{1/\gamma}$, which I keep explicit to show the cost of dependence. Under Polynomial Mixing it is slower, $\widetilde{\mathcal O}(M^{-q/(2q+3)})$, approaching the i.i.d. rate as $q\rightarrow\infty$.

As discussed in \citet{wu2024sparse} convergence of the model is a prerequisite but not sufficient for the convergence of the partial derivatives. Functions can converge without their derivatives converging unless the derivatives are suitably controlled. Convergence of the gradient requires two additional conditions on the design density. 

\begin{assumption}[Boundary condition]\label{ass:boundary_density}
Let $\mathcal W\subset\mathbb R^{d}$ denote the support of $W$, with
$\mathcal W^\circ$ a bounded Lipschitz domain and
$\mathcal W=\overline{\mathcal W^\circ}$. Let $p_W$ denote the density of
$W$. The density $p_W$ is continuous on $\mathcal W$, continuously
differentiable on $\mathcal W^\circ$, satisfies
\[
    p_W(w)>0
    \qquad\text{for all }w\in\mathcal W^\circ,
\]
and
\[
    p_W(w)=0
    \qquad\text{for all }w\in\partial\mathcal W.
\]
\end{assumption}

This assumption follows the boundary regularity condition used in
\citet{powell1989semiparametric}. Its role is technical: by requiring
$p_W(w)=0$ on $\partial\mathcal W$, the boundary term that appears in
integration by parts vanishes. Unlike \citet{wu2024sparse}, I do not impose
that the normal derivatives of the regression functions are zero at the
boundary. Instead, I place the restriction on the design density, leaving the
regression function unrestricted at the boundary apart from the smoothness
conditions needed for differentiation.

\begin{assumption}[Finite Fisher information]
\label{ass:score}
The score of the design density is square integrable:
\[
    \int_{\mathcal W^\circ}
    \frac{\norm{\partial_w p_W(w)}{2}^2}{p_W(w)}\,dw
    \leq b_1^2
\]
for some finite constant $b_1>0$.
\end{assumption}

Assumption \ref{ass:score} allows the score of the design density to become unbounded as $w$ approaches the boundary of the support, provided that it remains square integrable with respect to the distribution of $W$. The condition corresponds to requiring finite Fisher information of the design distribution and therefore rules out excessively irregular behavior of the density while being weaker than imposing a uniform bound on its score. Together with Assumption \ref{ass:boundary_density} this condition differs from the assumptions imposed in \citet{wu2024sparse}. However, as shown below, these alternative regularity conditions are sufficient to preserve the convergence rates for the gradient estimator.

\begin{lemma}\label{lemma: two parts for gradient}
Under Assumptions \ref{ass: J fixed} to \ref{ass:score}, the MISE of the
gradient of the model can be bounded by
\begin{align}\label{eq: bound jacob}
\mathbb E_{\mathbb D}
\left[
    \norm{\partial_w\hat h-\partial_wh_0}{L^2}^2
\right]
&\leq
\sqrt{\lambda}\,
J\left(\frac{r}{L}\right)^{2L}
\left[
    2J
    +
    \frac{L^2}{8}
    \max_{k\in\{2,\ldots,L-1\}}
    \left(\frac{r}{k}\right)^{2k}
\right]
\nonumber\\
&\quad+
\frac{1+b_1^2}{2\sqrt{\lambda}}
\mathbb E_{\mathbb D}
\left[
    \norm{\hat h-h_0}{L^2}^2
\right],
\end{align}
for any $\lambda>0$.
\end{lemma}

\begin{proof}
See Appendix~\ref{Proofs 3}.
\end{proof}

Lemma \ref{lemma: two parts for gradient} shows that model convergence
alone is not sufficient to establish convergence of the gradient. The
additional terms are controlled by the uniform derivative bounds of the
DNN class. We can now state the gradient convergence rates under the
different dependence regimes.

\begin{theorem}[Gradient MISE under different dependence regimes]
\label{thm: grad-mise-rates-dependence}
Suppose that Assumptions \ref{ass: J fixed}--\ref{ass:score} hold and that the data follow one
of the regimes (i)--(iii). Then
\[
    \mathbb E_{\mathbb D}\left[\norm{\partial_w\widehat h-\partial_w h_0}{L^2}^2\right]
    =\widetilde{\mathcal O}\left(\mu_M^{-1/4}\right),
\]
where
\[
    \mu_M=M \ \text{in (i)},\qquad
    \mu_M\asymp \frac{M}{(\log M)^{1/\gamma}} \ \text{in (ii)},\qquad
    \mu_M\asymp M^{\frac{2q}{2q+3}} \ \text{in (iii)}.
\]
The rate follows from Lemma~\ref{lemma: two parts for gradient} by choosing
$\lambda$ of the same order as the model MISE in Theorem~\ref{thm:mise-rates-dependence}.
\end{theorem}
\begin{proof}
See Appendix~\ref{Proofs 3}.

\end{proof}

This second theorem gives us the rate of convergence of the Jacobian of the model for different levels of sample dependency. Under full independence we are back to \citet{wu2024sparse} and slower rates are achieved when assuming some $\beta$-mixing dependency. These rates are essential for the final rate of convergence of the elasticities.  For the Jacobian of $g(.)$ in principle other methods could be used, even parametric or semiparametric methods if the researcher has prior knowledge of the functional form. This paper therefore imposes the following high-level assumption:
\begin{assumption}\label{ass: reduce form rate}
First, the Jacobians $\partial_z g_0$ and $\partial_z\widehat g$ are uniformly bounded: for some constant $b_g<\infty$,
\[
    \sup_{(x,z)}\norm{\partial_z g_0(x,z)}{op}\le b_g
    \qquad\text{and}\qquad
    \sup_{(x,z)}\norm{\partial_z\widehat g(x,z)}{op}\le b_g .
\]
Second, in each of the regimes (i)--(iii), the first-stage estimator satisfies
\[
    \mathbb E_{\mathbb D}
    \left[
        \norm{\partial_z \widehat g-\partial_z g_0}{L^2}^{2}
    \right]
    =
    \widetilde{\mathcal O}\left(\mu_M^{-1/4}\right),
\]
where
\[
    \mu_M=M \ \text{in (i)},\qquad
    \mu_M\asymp \frac{M}{(\log M)^{1/\gamma}} \ \text{in (ii)},\qquad
    \mu_M\asymp M^{\frac{2q}{2q+3}} \ \text{in (iii)}.
\]
\end{assumption}
These rates are natural when the first-stage function is estimated using
the same DNN methodology as the demand function, since the preceding
gradient convergence results can be applied analogously to $g_0$.
Alternatively, practitioners may impose additional structure on the first
stage, for example a correctly specified linear reduced form estimated by
OLS, which yields faster first-stage rates. In either case, the final
elasticity rate is governed by the slower nonparametric estimation of the
demand gradient.

We now combine the previous results into a rate for the elasticities. Write
$\epsilon_0:=\tilde{\boldsymbol\epsilon}$ for the true conditional elasticity matrix of
Theorem~\ref{thm:Id_beta}, and let $\widehat\epsilon$ be its plug-in estimator, obtained by
replacing $h_0$ and $g_0$ in \eqref{eq:id_formula} with $\widehat h$ and $\widehat g$.
Since this formula involves the inverse of $Q$, I impose the following condition to
ensure that the estimated matrix is well conditioned in finite samples.
\begin{assumption}\label{ass: min eigen}
Define
\[
    Q_0(x,z):=\partial_z g_0(x,z)^\top\partial_z g_0(x,z)
    \qquad\text{and}\qquad
    \widehat Q(x,z):=\partial_z\widehat g(x,z)^\top\partial_z\widehat g(x,z).
\]
There exist constants $c_0,c>0$ such that, for all $(x,z)$ in the support
$\mathcal X\times\mathcal Z$ of $(\mathbf X_m,\mathbf Z_m)$,
\[
    \lambda_{\min}\bigl(Q_0(x,z)\bigr)\ge c_0
    \qquad\text{and}\qquad
    \lambda_{\min}\bigl(\widehat Q(x,z)\bigr)\ge c .
\]
\end{assumption}

We can now state the rate of convergence of the conditional elasticity estimator.

\begin{theorem}[Rate of convergence of the conditional elasticities]\label{thm: rate elast}
Suppose that Assumptions \ref{ass: J fixed} to \ref{ass: min eigen} hold, together with
Assumption~\ref{ass:beta-mixing} in regimes (ii) and (iii). Then
\[
    \mathbb E_{\mathbb D}\left[\norm{\widehat\epsilon-\epsilon_0}{L^2}^2\right]
    =\widetilde{\mathcal O}\left(\mu_M^{-1/4}\right),
\]
where
\[
    \mu_M=M \ \text{in (i)},\qquad
    \mu_M\asymp \frac{M}{(\log M)^{1/\gamma}} \ \text{in (ii)},\qquad
    \mu_M\asymp M^{\frac{2q}{2q+3}} \ \text{in (iii)}.
\]
\end{theorem}
\begin{proof}
See Appendix~\ref{Proofs 3}.

\end{proof}

This last theorem gives us the rates of the elasticity estimation for different dependence regimes. As a remark, dimensionality enters the complexity bounds
through $\log(d_\Theta)$. As in \citet{wu2024sparse}, the $\ell_1$-norm constraint on the sparse
DNN class yields a complexity bound in which the number of network
parameters enters only through $\log(d_\Theta)$. Consequently, increases
in the input dimension affect the convergence rates only through
logarithmic factors.

A natural extension of this paper is to provide valid inference for the estimates of conditional elasticities. At present, due to the slow convergence rates of the nuisances, the theory from \citet{chernozhukov2018double} and \citet{chernozhukov2022locally} cannot be used to make the estimation locally robust\footnote{Two possible solutions: in low-dimensional problems ($d\le 4)$ using higher-order kernels and imposing the same degree of smoothness as here (two bounded derivatives); or the higher order orthogonality requirements from the working paper by \citet{bonhomme2026higherorderneymanorthogonalitymomentcondition}.}. Therefore, for the moment, this paper only focuses on the point estimation of conditional and average elasticities.

\section{Monte Carlo Analysis}\label{MC}

This section presents a Monte Carlo analysis designed to assess the finite-sample performance of the estimator and to complement the theoretical results established in the previous sections. In particular, I compare the proposed method with conventional parametric alternatives under a range of data-generating processes (DGPs). Each DGP tries to mimic the context of my real data application. I assume there exist $G=83$ different geographical markets (stores) and $T\in\{12,60,120,370\}$ different periods (weeks), which implies $M=GT\in\{996,4980,9960,30710\}$ where the last one is approximately the same as the number of observations in the real data application. All the shocks are generated in two ways: independent across stores and weeks, and following a stationary AR(1) process over weeks within each store, with autoregressive coefficient $0.6$ and independent across stores. The marginal distribution of each shock is the same in both cases, so that the only difference between them is the dependence over time.

I want to show the performance of the method under different DGPs. In each of them I will consider $J=4$ products and a vector $X_m$ of $12$ market characteristics, drawn from a standard normal distribution and common to all products, whose product-specific coefficients $\beta_j$ are drawn once and kept fixed across replications. First, a linear specification where the logarithm of prices enters linearly on the log-demand equation,
\begin{align}
    \log(s_{jm})= b_j +\sum_{k=1}^{J}\Sigma_{jk}\log(p_{km})+\xi_{jm} +\beta_j^\top X_m+u_{jm},
\end{align}
where $\log(s_{jm})$ is the log share of product $j$ in market $m$, $b_j=-2+0.1(j-1)$, and $\Sigma$ is the $4\times4$ matrix with $-3$ in the diagonal and $0.5$ in the off-diagonal elements; $\xi_{jm}$ is the unobserved component that might be correlated with prices. In this case $\xi_{m} \sim \mathcal{N}(0, 0.35I_{4\times 4})$. The vector of random variables $u_m$ represents the remaining error term and $u_m \sim \mathcal{N}(0,0.1I_{4\times 4})$. Finally, $\log(p_{jm})$ is the logarithm of the price of product $j$ in market $m$:
\begin{align}
    \log(p_{jm})=1.2+0.8\xi_{jm}+0.8Z_{jm}+\eta_{jm},
\end{align}
where $Z_{jm}$ is a valid instrument for each price, $Z_{jm} \sim \mathcal{N}(0,1)$, and $\eta_{jm}\sim \mathcal{N}(0,0.35)$ is the remaining error term. Therefore, given this specification, the true elasticity is represented as the matrix $\Sigma$.

Second, a multinomial logit model where prices enter linearly in the demand equation,
\begin{equation}\label{linear utility}
U_{ijm}=\delta_{j}+\alpha P_{jm}+\beta_j^\top X_m+\xi_{jm}+\nu_{ijm},
\end{equation}
where the previous equation represents the utility of agent $i$ from buying product $j$ in market $m$, with $\alpha=-0.3$ and $\delta_j=(0,0.2,0.4,0.6)$. The vector of market characteristics observed by the researcher is $X_{m}$. The variable $\xi_{jm}\sim \mathcal{N}(0,0.35^2) $ are unobserved characteristics of product $j$ in market $m$, which are the source of the endogeneity and they are independent across alternatives and markets. $P_{jm}$ is the price of product $j$ in market $m$. The results of this model are driven by the assumption that the idiosyncratic taste that individuals have for each alternative, $\nu_{ijm}$, follows an Extreme Value Type I distribution. Therefore, the probability that agent $i$ in market $m$ chooses alternative $j$ is represented by
\begin{equation}
\label{prob mnl}
    \mathbb{P}(y_{im}=j |X_m,P_m,\xi_m)=\frac{e^{\delta_{j}+\alpha P_{jm}+\beta_j^\top X_m+\xi_{jm}}}{\sum_{k=1}^{{J}}e^{\delta_{k}+\alpha P_{km}+\beta_k^\top X_m+\xi_{km}}}.
\end{equation}
In line with the theory, I assume that I observe the true shares, which are given by Equation \eqref{prob mnl}, and there is no outside good. Therefore, I move from a simple linear relation to this nonlinear relationship between sales and prices. Prices are generated from a reduced form equation depending on instruments (which in this setting could be cost shifters),
\begin{align}
\label{eq: fs mnl}
    P_{jm} =10 + 0.8\xi_{jm}+2Z_{jm}+u_{jm},
\end{align}
where $Z_{jm}$ are random standard normal variables and $u_{jm}\sim\mathcal{N}(0,1.7)$ is an independent price shock, so that the unobserved characteristic is not a deterministic function of the first-stage residual. For simplicity, I assume that the reduced form is linear and for each method I will assume correct specification of it by using OLS. As explained before this first step could be nonlinear and estimated using the same DNN method but I simplify the problem in this way.

I also consider a multinomial logit in which the utility is quadratic in prices, both in the price of the product itself and in the prices of its competitors. This breaks the linearity in prices of the previous model, so the marginal effect of the own price is not constant and the cross-price effects are not restricted to be proportional to the own-price coefficient. The utility of agent $i$ from buying product $j$ in market $m$ is
\begin{equation}\label{quadratic utility}
U_{ijm}=\delta_{j}+a_1P_{jm}+a_2P_{jm}^2+c_1\sum_{k\neq j}P_{km}+c_2\sum_{k\neq j}P_{km}^2+\beta_j^\top X_m+\xi_{jm}+\nu_{ijm},
\end{equation}
with $a_1=-0.10$, $a_2=-0.02$, $c_1=0.03$ and $c_2=0.003$, so that the marginal utility of the own price at the average price ($P=5$) is $a_1+2a_2P=-0.30$, as in the linear model, whereas the marginal utility of each competitor's price is $c_1+2c_2P=0.06$. The remaining elements are as before: $\delta_j=(0,0.2,0.4,0.6)$, $\xi_{jm}\sim\mathcal{N}(0,0.35^2)$, and $\nu_{ijm}$ follows an Extreme Value Type I distribution. Therefore, the probability that agent $i$ in market $m$ chooses alternative $j$ is
\begin{equation}
\label{prob quad}
    \mathbb{P}(y_{im}=j |X_m,P_m,\xi_m)=\frac{e^{V_{jm}}}{\sum_{k=1}^{J}e^{V_{km}}},
\end{equation}
where $V_{jm}$ denotes the right-hand side of Equation \eqref{quadratic utility} without $\nu_{ijm}$. Prices are generated from the same reduced form as in the previous model in Equation \eqref{eq: fs mnl}.

Finally, I consider a more complex random utility model succh as the Nested Logit. This model allows for more complex substitution patterns across alternatives by grouping them into nests. The utility of agent $i$ from buying product $j$ is the one in Equation \eqref{linear utility}, but the idiosyncratic taste $\nu_{ijm}$ is now allowed to be correlated across the products of the same nest. I consider two nests, $B_1=\{1,2\}$ and $B_2=\{3,4\}$, and a dissimilarity parameter $\lambda=0.6$ (the model reduces to the MNL when $\lambda=1$). Let $V_{jm}=\delta_{j}+\alpha P_{jm}+\beta_j^\top X_m+\xi_{jm}$ and let $B(j)$ denote the nest that contains product $j$. Then the probability that agent $i$ in market $m$ chooses alternative $j$ is
\begin{equation}
\label{prob nl}
    \mathbb{P}(y_{im}=j |X_m,P_m,\xi_m)=\frac{e^{V_{jm}/\lambda}\left(\sum_{k\in B(j)}e^{V_{km}/\lambda}\right)^{\lambda-1}}{\sum_{h=1}^{2}\left(\sum_{k\in B_h}e^{V_{km}/\lambda}\right)^{\lambda}}.
\end{equation}
This creates an extra layer of nonlinearity that makes the estimation of elasticities more complex, since the substitution patterns are no longer driven only by the shares and the independence of irrelevant alternatives does not hold. Again, I assume that I observe the true shares, given by Equation \eqref{prob nl}, and the true elasticities are computed analytically from them. The first step is the same as in the MNL: prices are generated from the reduced form
\begin{align*}
    P_{jm} =10 + 0.8\xi_{jm}+2Z_{jm}+u_{jm},
\end{align*}
with $Z_{jm}\sim\mathcal{N}(0,1)$ and $u_{jm}\sim\mathcal{N}(0,1.7)$, and for each method I assume correct specification of this linear first step by using OLS with the instruments and the covariates.

For each DGP, I compare the estimator proposed in this paper (\textit{Nonparametric}) with two
parametric alternatives: a 2SLS log-log regression (\textit{IV log-log}), and a multinomial logit
with utility linear in prices, estimated by 2SLS after the inversion of \citet{berry1994estimating}
(\textit{MNL Berry}). Since there is no outside good, the inversion uses the last product as the
reference, and the price differences with respect to it are instrumented with the corresponding
differences in the instruments. In all three methods the first stage is correctly specified.
Hence \textit{IV log-log} is correctly specified in the log-log design and \textit{MNL Berry} in the
linear MNL design, while both are misspecified in the quadratic and nested logit designs. The
nonparametric estimator uses prices, instruments and covariates as inputs to the network, as in
the empirical application; implementation details are reported in Appendix~\ref{app:implementation}.

For each design and sample size, I compute $R=1{,}000$ replications, both with i.i.d.\ shocks
(Table~\ref{tab:app_avg_iid}) and with shocks that follow an AR(1) process over weeks within each
store (Table~\ref{tab:app_avg_ar1} in Appendix~\ref{app:addmc}). For the own-price elasticity of product 1 and the
cross-price elasticity of product 1 with respect to the price of product 2, I report the
percentage bias and the RMSE of the average elasticity. Since my theoretical results concern the
conditional elasticity, I also report the conditional error: the root mean squared Frobenius
distance between the estimated elasticity matrix and the conditional elasticity
$\mathbb E[\boldsymbol\epsilon(X,P,\xi)\mid X,Z,P]$. 

Results in both tables are very similar; dependence mainly increases the errors at the smallest
sample size. When one of the parametric benchmarks is correctly specified, it outperforms the
nonparametric estimator, as expected: in the log-log design, the RMSE of the \textit{IV log-log}
own- (cross-) price elasticity falls from 0.027 (0.022) at $M=996$ to 0.005 (0.004) at
$M=30{,}710$ under i.i.d.\ shocks, and in the MNL design the RMSE of \textit{MNL Berry} falls from
0.032 (0.008) to 0.006 (0.001). The misspecified benchmark, by contrast, is biased, and its bias
does not shrink with the sample size: \textit{MNL Berry} underestimates the cross-price elasticity by
54\% in the log-log design, and \textit{IV log-log} underestimates the own-price elasticity by
9\% in the MNL design. The same holds in the quadratic and nested logit designs, where neither
benchmark is correctly specified. In the quadratic design both are biased for both elasticities,
by $-6.8\%$ (\textit{MNL Berry}) and $-14\%$ (\textit{IV log-log}) for the own-price elasticity and
by about $10\%$ and $7\%$ for the cross-price elasticity; in the nested logit design,
\textit{MNL Berry} underestimates the cross-price elasticity by 47\% and \textit{IV log-log} the
own-price elasticity by 11\%. In all these cases, the RMSE of a misspecified estimator falls
only until it reaches the size of its bias.

The nonparametric estimator of the average elasticities has a small bias in every design, at
most 4\% in absolute value, and its RMSE falls with the sample size. Under i.i.d.\ (AR(1))
shocks, the RMSE of the own-price elasticity falls from 0.028 (0.038) at $M=996$ to 0.017
(0.019) at $M=30{,}710$ in the log-log design, from 0.067 (0.085) to 0.040 (0.041) in the MNL
design, from 0.076 (0.096) to 0.050 (0.051) in the quadratic design, and from 0.100 (0.130) to
0.051 (0.054) in the nested logit design; the cross-price elasticity behaves similarly. In the
quadratic design, the nonparametric estimator is therefore far more accurate than either
benchmark at every sample size (own-price RMSE of 0.050, against 0.357 for \textit{MNL Berry} and
0.739 for \textit{IV log-log}, at $M=30{,}710$), and in the nested logit design it is more
accurate than \textit{MNL Berry} for both elasticities and than \textit{IV log-log} for the
own-price elasticity. The small bias of \textit{IV log-log} in the average elasticity is not evidence
that the design is well approximated by constant elasticities: its conditional error is $40–54\%$ of the size of the true elasticities and does not decrease with the sample size: nearly all of it comes from the heterogeneity across markets, which a constant-elasticity model cannot represent.

The conditional error, which measures the accuracy of the estimated conditional elasticity
function in the Frobenius norm and is the object of my theoretical results, also declines with
the sample size in every design: under i.i.d.\ shocks, from 0.327 to 0.163 in the log-log design,
from 0.790 to 0.649 in the MNL design, from 1.846 to 1.754 in the quadratic design, and from
1.233 to 0.963 in the nested logit design. As for the average elasticities, most of the decline
occurs between $M=996$ and $M=4{,}980$. The conditional error of \textit{MNL Berry} is not directly
comparable, since it targets the realised elasticity, whose distance to the conditional
elasticity cannot be eliminated by any estimator (see the notes to the tables).

\begin{figure}[H]
    \centering
        \caption{Heterogeneity Cross-product elasticity of product 2 with respect to price 1}
    \includegraphics[width=0.8\linewidth]{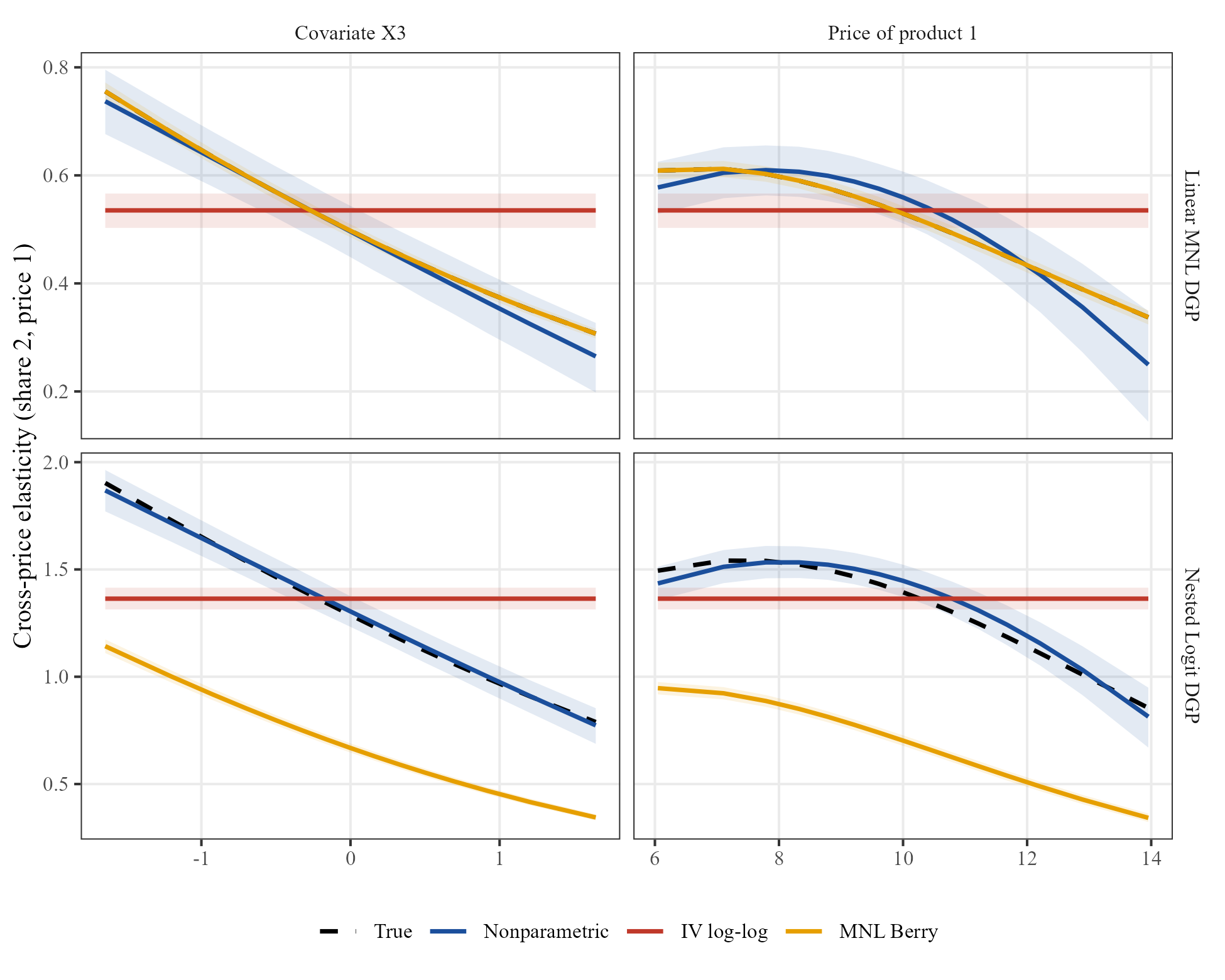}
    \label{fig:het_mc}
    \begin{minipage}{\textwidth}
    \footnotesize
\textit{Notes:} Average over 1{,}000 replications ($M=9{,}960$, i.i.d.\ shocks) of each method's elasticity when
covariate $X_3$ (left) or the price of product 1 (right) is set to each value of a grid, all other inputs as
observed. Top: multinomial logit DGP; bottom: nested logit DGP. Shaded bands: 5th--95th percentiles across
replications. Along the price axis, the logit's demand shock is shifted with the first-stage residual (control
function), so that all curves estimate the same conditional elasticity.
\end{minipage}
\end{figure}

Figure~\ref{fig:het_mc} illustrates what the conditional error captures. It shows how the cross-price elasticity of product 2 with respect to the price of product 1 varies along a covariate ($X_3$) and along the price of product 1, averaged over 1{,}000 replications with $M=9{,}960$. IV log-log estimates a single elasticity for all markets, a flat line, even though the true elasticity varies substantially along both dimensions. In the multinomial logit design, both the logit and the nonparametric estimator follow the true curve. In the nested logit design, the logit misses both the level and the slope of the true curve, while the nonparametric estimator still follows it closely along both dimensions. This is the pattern behind the conditional errors in Tables~\ref{tab:app_avg_iid} and~\ref{tab:app_avg_ar1}: IV log-log estimates the average elasticity reasonably well but none of its variation across markets, and the logit captures it only when correctly specified.

\begin{sidewaystable}
\centering
\renewcommand{\arraystretch}{1.0}
\caption{Average elasticities (bias \% and RMSE in parentheses) and conditional error, i.i.d. shocks}
\label{tab:app_avg_iid}
\footnotesize
\setlength{\tabcolsep}{3pt}
\begin{tabular}{llrrrrrrrrr}
\toprule
 & & \multicolumn{3}{c}{Own price, $\varepsilon_{11}$} & \multicolumn{3}{c}{Cross price, $\varepsilon_{12}$} & \multicolumn{3}{c}{Conditional error} \\
\cmidrule(lr){3-5}\cmidrule(lr){6-8}\cmidrule(lr){9-11}
DGP & $M$ & Nonparametric & MNL Berry & IV log-log & Nonparametric & MNL Berry & IV log-log & Nonparametric & MNL Berry & IV log-log \\
\midrule
Log-log & 996 & -0.2 (0.028) & 9.4 (0.362) & 0.0 (0.027) & 0.1 (0.026) & -54.3 (0.272) & 0.1 (0.022) & 5.2 (0.327) & 176.2 (11.001) & 1.5 (0.095) \\
 & 4{,}980 & -0.2 (0.019) & 9.3 (0.298) & 0.0 (0.012) & -0.1 (0.018) & -54.4 (0.272) & 0.0 (0.010) & 3.1 (0.194) & 177.2 (11.067) & 0.7 (0.042) \\
 & 9{,}960 & -0.2 (0.018) & 9.4 (0.292) & 0.0 (0.008) & -0.1 (0.017) & -54.4 (0.272) & 0.0 (0.007) & 2.8 (0.175) & 177.3 (11.075) & 0.5 (0.029) \\
 & 30{,}710 & -0.2 (0.017) & 9.4 (0.285) & 0.0 (0.005) & -0.2 (0.016) & -54.4 (0.272) & 0.0 (0.004) & 2.6 (0.163) & 177.3 (11.071) & 0.3 (0.017) \\
\addlinespace[2pt]
MNL & 996 & -0.9 (0.067) & 0.0 (0.032) & -9.4 (0.245) & -2.4 (0.061) & 0.0 (0.008) & 4.4 (0.069) & 13.9 (0.790) & 13.8 (0.781) & 39.8 (2.261) \\
 & 4{,}980 & -1.0 (0.041) & 0.0 (0.014) & -9.2 (0.232) & -2.4 (0.034) & 0.0 (0.003) & 4.5 (0.038) & 11.8 (0.670) & 13.7 (0.778) & 39.6 (2.249) \\
 & 9{,}960 & -1.0 (0.040) & 0.0 (0.010) & -9.3 (0.233) & -2.0 (0.032) & 0.0 (0.002) & 4.4 (0.032) & 11.6 (0.657) & 13.7 (0.777) & 39.6 (2.248) \\
 & 30{,}710 & -1.0 (0.040) & 0.0 (0.006) & -9.3 (0.232) & -2.1 (0.031) & 0.0 (0.001) & 4.5 (0.029) & 11.4 (0.649) & 13.7 (0.777) & 39.6 (2.247) \\
\addlinespace[2pt]
Quadratic & 996 & -0.4 (0.076) & -6.8 (0.362) & -14.1 (0.760) & -3.1 (0.075) & 9.9 (0.101) & 6.8 (0.126) & 14.4 (1.846) & 21.5 (2.753) & 54.4 (6.950) \\
 & 4{,}980 & -0.4 (0.051) & -6.8 (0.358) & -13.9 (0.736) & -3.4 (0.056) & 10.0 (0.102) & 7.1 (0.085) & 13.9 (1.770) & 21.5 (2.749) & 54.3 (6.937) \\
 & 9{,}960 & -0.4 (0.050) & -6.8 (0.358) & -14.0 (0.741) & -3.4 (0.055) & 10.0 (0.101) & 6.8 (0.077) & 13.7 (1.756) & 21.5 (2.749) & 54.3 (6.936) \\
 & 30{,}710 & -0.4 (0.050) & -6.8 (0.357) & -14.0 (0.739) & -3.4 (0.054) & 9.9 (0.101) & 7.0 (0.073) & 13.7 (1.754) & 21.5 (2.749) & 54.3 (6.935) \\
\addlinespace[2pt]
Nested logit & 996 & -0.3 (0.100) & -2.2 (0.100) & -10.9 (0.422) & -0.1 (0.088) & -47.2 (0.761) & 2.7 (0.114) & 14.0 (1.233) & 28.0 (2.463) & 47.6 (4.192) \\
 & 4{,}980 & -0.5 (0.055) & -2.2 (0.087) & -10.7 (0.398) & 0.0 (0.046) & -47.2 (0.761) & 2.7 (0.061) & 11.4 (1.003) & 28.0 (2.460) & 47.4 (4.174) \\
 & 9{,}960 & -0.5 (0.052) & -2.2 (0.085) & -10.8 (0.401) & 0.2 (0.044) & -47.2 (0.761) & 2.6 (0.052) & 11.1 (0.977) & 27.9 (2.460) & 47.4 (4.173) \\
 & 30{,}710 & -0.5 (0.051) & -2.3 (0.084) & -10.8 (0.399) & 0.2 (0.044) & -47.2 (0.761) & 2.7 (0.047) & 10.9 (0.963) & 27.9 (2.459) & 47.4 (4.171) \\
\bottomrule
\end{tabular}
\par\smallskip\parbox{\linewidth}{\footnotesize\textit{Notes:} For the own- and cross-price elasticities, percentage bias, $100\,(\bar{\hat\varepsilon}-\bar\varepsilon)/\bar\varepsilon$, of the sample-average elasticity, with the RMSE (in elasticity units) in parentheses. The conditional error is $\big(\frac{1}{R}\sum_r\frac{1}{M}\sum_m\|\hat E_m^{(r)}-E_{0,m}\|_F^2\big)^{1/2}$, where $E_{0,m}=\mathbb{E}[\epsilon(X_m,P_m,\xi_m)\mid X_m,Z_m,P_m]$, reported in parentheses; the main entry is the same error relative to the size of the true elasticities (\%), $100\,\big(\sum_r\frac{1}{M}\sum_m\|\hat E_m^{(r)}-E_{0,m}\|_F^2\big)^{1/2}\big/\big(\sum_r\frac{1}{M}\sum_m\|E_{0,m}\|_F^2\big)^{1/2}$. The error of the realised elasticity against $E_0$, which no estimator that does not observe $\xi_m$ can remove, is 0.00 (Log-log), 0.78 (MNL), 1.32 (Quadratic), 1.51 (Nested logit). $R=1{,}000$ replications. \textit{MNL Berry} is the logit of \citet{berry1994estimating} estimated by 2SLS; in the log-log DGP it is applied to normalised shares.}
\end{sidewaystable}

\section{Application}\label{App}
\begin{figure}[H]
    \caption{Location of Dominick's stores around the metropolitan area of Chicago.}
    \label{fig:store_map}
    \centering
    \includegraphics[width=0.5\linewidth]{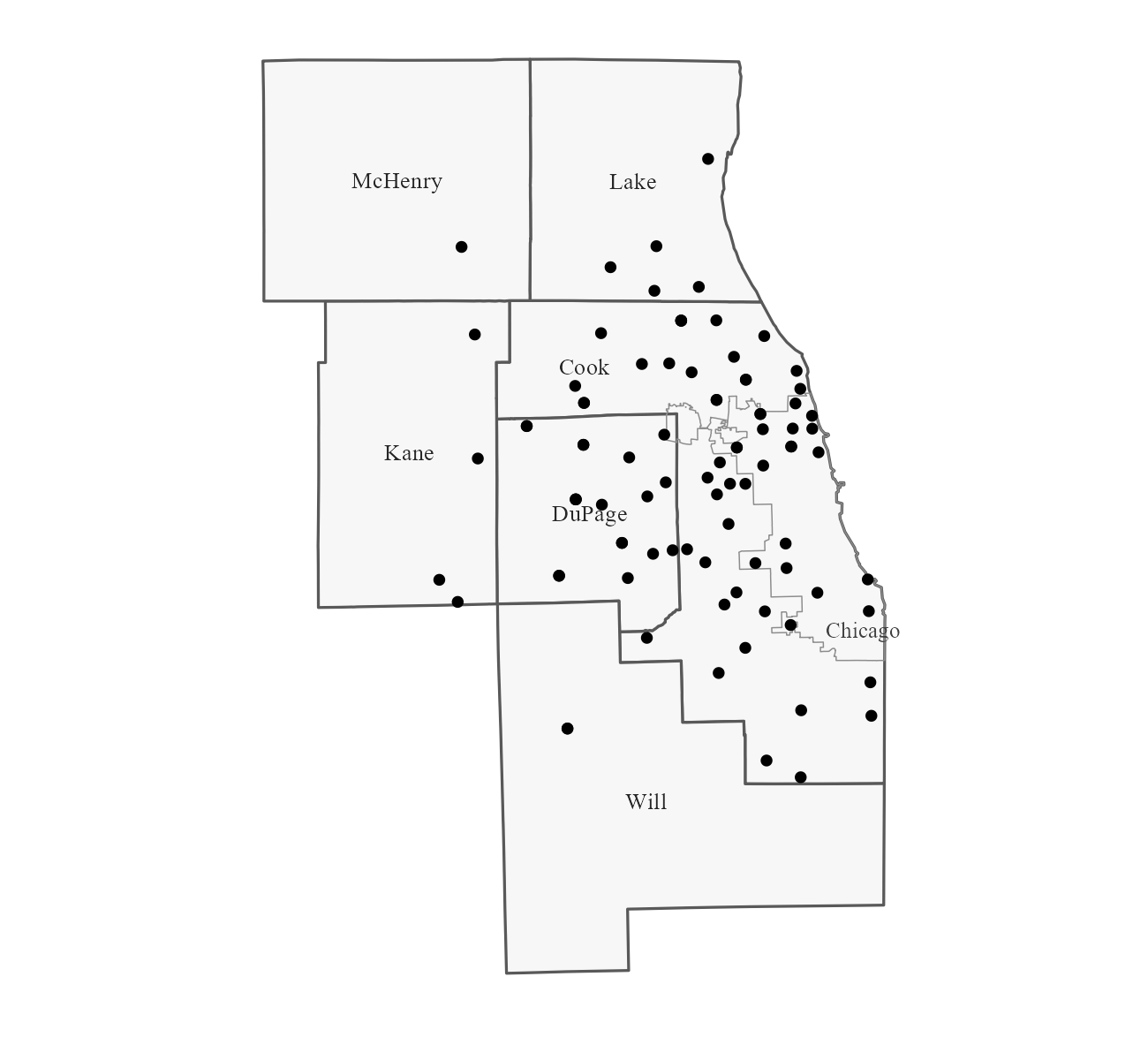}
    \begin{minipage}{\textwidth}
\footnotesize
\textit{Notes:} 89 Dominick's stores around Chicago's metropolitan area. The ZIP codes were obtained from the Kilts Dominick's store table; centroids and boundaries from U.S. Census Bureau TIGER/Line files.
\end{minipage}
\end{figure}

I apply the method to the Dominick's dataset from the Kilts Center for Marketing at the
University of Chicago Booth School of Business. This is a store-level retail scanner dataset
from Dominick's Finer Foods (DFF) stores in the Chicago metropolitan area, covering 25 product
categories and more than 3,500 UPCs between 1989 and 1997. It contains weekly information on
quantities sold and prices at the UPC level, together with demographic and geographic
characteristics of each store's trading area. Figure~\ref{fig:store_map} shows the location of
the stores.
I study the soft-drink category in the Dominick's data and focus on the four
top-selling cola brands by volume: Coke, Pepsi, Royal Crown (RC), and Dominick's
own cola (Dom). Because I restrict attention to these four brands and do not
include an outside good, the estimated elasticities measure substitution within
the cola category, conditional on purchasing one of the four brands; they are
elasticities of conditional shares and do not capture changes in total category
volume. Brands are sold in several packaging formats (cans, bottles, multipacks,
and so on), so, following \citet{miller2021oligopolistic}, I normalize all
quantities to ounces. The market is a store--week $(m,t)$. Let $q_{jmt}$ be the
ounces of brand $j$ sold in market $(m,t)$; the share is
$s_{jmt}=q_{jmt}/\sum_{k=1}^{4}q_{kmt}$, and the price $p_{jmt}$ is the price per
ounce, averaged across the UPCs of brand $j$ using fixed weights (each UPC's total
ounces over the sample) so that the price index does not reflect weekly changes in
package mix.

To obtain a balanced panel (and satisfy the positivity assumption) I keep the store-weeks in which all four brands have a price and sales record. This leaves me with $94.82\%$ of the total sample, which implies 30,692 observations: 83 stores over 390 weeks. Table \ref{tab:descriptive_brand} presents the main descriptive statistics of the data. Some demographic descriptive statistics appear in Table~\ref{tab:descriptive_demographics} in Appendix~\ref{app extra}. 

\begin{table}[H]
\centering
\caption{Descriptive statistics of price and quantity by brand.}
\label{tab:descriptive_brand}
\small
\setlength{\tabcolsep}{4pt}
\begin{tabular}{lrrrrrrrr}
\toprule
Brand & $N$ & \begin{tabular}[b]{@{}c@{}}Mean price\\(\$/oz)\end{tabular} & \begin{tabular}[b]{@{}c@{}}SD\\price\end{tabular} &
\begin{tabular}[b]{@{}c@{}}Mean units\\(oz)\end{tabular} & \begin{tabular}[b]{@{}c@{}}SD\\units\end{tabular} & \begin{tabular}[b]{@{}c@{}}Mean\\share\end{tabular} & \begin{tabular}[b]{@{}c@{}}SD\\share\end{tabular} & \begin{tabular}[b]{@{}c@{}}$F$-stat\end{tabular} \\
\midrule
Pepsi        & 30,692 & 0.0243 & 0.0022 & 111,033.8 & 117,446.7 & 0.5069 & 0.1737 & 13,928.18\\
Coke Classic & 30,692 & 0.0234 & 0.0025 &  65,611.5 &  69,459.4 & 0.3230 & 0.1799 & 18,835.60 \\
Dom   & 30,692 & 0.0138 & 0.0016 &   9,239.6 &  10,167.5 & 0.0588 & 0.0614 & 47,062.63\\
RC           & 30,692 & 0.0207 & 0.0028 &  18,046.8 &  19,791.2 & 0.1113 & 0.1003 & 12,342.56\\
\bottomrule
\end{tabular}
\begin{minipage}{0.95\textwidth}
\vspace{0.5em}
\footnotesize
\textit{Notes:} Statistics are computed over store-week observations in the
estimation sample. Prices are measured in dollars per ounce and quantities in
ounces. Market shares are expressed as fractions.
\end{minipage}
\end{table}

The model I will estimate with the DNN is
\begin{align}
    \log(s_{jmt})=\mathbb{E}\left[\log(s_{jmt})\mid \log(\mathbf{P}_{mt}),X_{jmt},Z_{jmt}\right]+u_{jmt},
\end{align}
where the exogenous covariates $X_{jmt}$ include the store-level demographic variables reported in Table~\ref{tab:descriptive_demographics} in Appendix~\ref{app extra}, holiday dummies, and a time trend.

I instrument price with two variables, $Z_{jmt}=(z^{\mathrm{LOO}}_{jmt}, z^{\mathrm{cost}}_{jmt})$. The first is a Hausman-style leave-one-out instrument \citep{hausman1996valuation, nevo2001measuring}, based on the same product's price in other markets during the same week:
\begin{align}
    z^{\mathrm{LOO}}_{jmt}
    =
    \frac{1}{M_{jt}-1}
    \sum_{m'\neq m}\log P_{jm't},
\end{align}
where $M_{jt}$ is the number of stores selling product $j$ in week $t$. The identifying logic is that Dominick's, as a single chain, faces common wholesale and distribution cost shocks for brand $j$ that hit every store simultaneously, while local demand shocks $\xi_{jmt}$ are store-idiosyncratic; averaging brand $j$'s contemporaneous price across the other $M_{jt}-1$ stores in the chain isolates the common cost-driven component of price variation while netting out store-specific demand shocks.

The second instrument is an implied wholesale-cost measure of product $j$ at store $m$ in week $t$. Crucially, this margin is not computed from replacement or last-transaction cost, but from Dominick's average acquisition cost (AAC), an inventory-weighted moving average that the chain updates at the end of each week as $AAC_{t+1}$ is formed from newly purchased inventory (at that period's wholesale price) and the AAC of remaining stock \citep[Kilts Center Dominick's Data Manual and Codebook, Part 4;]{peltzman2000prices}. Because AAC adjusts only gradually as older, differently priced inventory is sold off, $z^{\mathrm{cost}}_{jmt}$ reflects lagged wholesale cost conditions rather than a real-time margin that would mechanically track store-level promotional pricing, lending it plausibility as an excluded cost shifter. This instrument has been previously proposed in the literature using this dataset \citep{fong2010private}. 

I run a simple linear regression as my specification of the first stage, \textit{i.e.}
\begin{equation}
    \log(P_{jmt})=\delta_0+\delta_1z_{jmt}^{\text{LOO}}+\delta_2z_{jmt}^{\text{cost}}+\gamma'X_{jmt}+v_{jmt},
\end{equation}
 Table \ref{tab:descriptive_brand} reports the F-statistics of excluding the instruments for each brand's price equation which suggest that the instruments are relevant for each of the endogenous prices. The first stage is exceptionally strong for all products: the excluded-instrument $F$-statistics are very large, so weak instruments are not a concern. Identification instead relies on the exclusion restrictions underlying the Hausman and cost instruments.

The main result is presented in Table \ref{tab:price_effects_dnn_mnl}. In Panel A, I present the results for the nonparametric average elasticity matrix. Although statistical inference lies outside the scope of this paper, I report, as a descriptive measure of the variability of the estimates, the interval defined by the 2.5th and 97.5th percentiles of the bootstrap distribution.\footnote{I do not establish the validity of the bootstrap for my estimator, so these
percentile ranges should not be interpreted as confidence intervals. Nevertheless, in
Appendix~\ref{app:addmc} I report simulation evidence for a multinomial logit model with linear latent utility and serially dependent shocks, showing that the empirical coverage of the block-bootstrap percentile ranges is close to the nominal level. This suggests that the procedure provides a reasonable descriptive measure of
sampling variability in this setting.} Panel B presents the results using a simple Multinomial Logit model with a linear utility function (\textit{MNL Berry}, as in Section~\ref{MC}) and the same set of covariates as in the nonparametric method. The \textit{MNL Berry} benchmark handles price endogeneity through a control-function estimator that adds the first-stage residual
to the share equation, so the benchmark and the nonparametric estimator rely on
the same exclusion restriction on the instruments. In this case, confidence intervals are obtained using the Delta method. Finally, Panel C reports the entry-by-entry differences between the two previous matrices. Again, the interval is reported only as a descriptive statistic, with the objective of showing how large these differences are relative to the variability captured by the bootstrap procedure. To facilitate the reading of the table, I add an $^{*}$ to those entries for which zero is not contained in the reported percentile range, indicating differences that appear consistently away from zero across the bootstrap distribution.

From Panel C in Table \ref{tab:price_effects_dnn_mnl}, we observe some clear patterns. First, \textit{MNL Berry} and the nonparametric method produce different estimates of the own-price elasticities, with several of these differences appearing consistently away from zero across the bootstrap distribution. In the case of Pepsi and RC, own-price elasticities are lower in absolute value when using the nonparametric method, while the opposite occurs for Coke and Dom cola.

In the case of cross-product elasticities, we observe that the responses to changes in the prices of national brands such as Pepsi and Coke tend to be differently estimated by the parametric and nonparametric methods. One possible explanation for these discrepancies is the homogeneous substitution pattern imposed by the MNL model, while the nonparametric method allows for a more flexible substitution pattern across products.

For changes in the price of Pepsi, all cross-product elasticities are larger under \textit{MNL Berry}, implying that the parametric model estimates stronger responses of the other brands to changes in Pepsi's price than the nonparametric method. This difference is particularly large for the elasticity of Dominick's private-label cola sales. For changes in Coke's price, instead, the parametric method produces an elasticity for Pepsi similar to the nonparametric estimate, while it produces smaller cross-price elasticities for the lower-priced brands. Overall, these patterns are consistent with the restrictions imposed by the MNL substitution structure playing an important role in the estimated cross-product responses.
\raggedbottom
\begin{sidewaystable}
\centering
\renewcommand{\arraystretch}{1.0}
\footnotesize
\caption{Price Effects: Nonparametric and MNL Berry Estimates}
\label{tab:price_effects_dnn_mnl}
\begin{tabular}{lcccc}
\toprule
& \multicolumn{4}{c}{Price product} \\
\cmidrule(lr){2-5}
Share product
& Pepsi
& Coke Classic
& Dom 
& RC \\
\midrule

\multicolumn{5}{l}{\textbf{Panel A: Nonparametric}} \\[2pt]

Pepsi
& $-2.375^{*}$ \; $[-2.689,-1.853]$
& $ 1.511^{*}$ \; $[1.345,1.915]$
& $ 0.292^{*}$ \; $[0.131,0.490]$
& $ 0.295^{*}$ \; $[0.005,0.465]$ \\

Coke Classic
& $ 2.230^{*}$ \; $[1.964,2.657]$
& $-4.784^{*}$ \; $[-5.378,-4.554]$
& $ 0.300^{*}$ \; $[0.100,0.501]$
& $ 0.754^{*}$ \; $[0.381,0.971]$ \\

Dom 
& $ 1.144^{*}$ \; $[0.588,1.641]$
& $ 2.383^{*}$ \; $[2.201,2.872]$
& $-3.419^{*}$ \; $[-3.746,-3.157]$
& $ 0.392^{*}$ \; $[0.008,0.654]$ \\

RC
& $ 2.219^{*}$ \; $[1.727,2.911]$
& $ 3.406^{*}$ \; $[2.810,3.708]$
& $ 0.491^{*}$ \; $[0.193,0.839]$
& $-3.678^{*}$ \; $[-4.277,-3.291]$ \\

\midrule

\multicolumn{5}{l}{\textbf{Panel B: MNL Berry}} \\[2pt]

Pepsi
& $-2.921^{*}$ \; $[-3.012,-2.830]$
& $ 1.789^{*}$ \; $[1.689,1.880]$
& $ 0.183^{*}$ \; $[0.171,0.195]$
& $ 0.543^{*}$ \; $[0.503,0.584]$ \\

Coke Classic
& $ 2.947^{*}$ \; $[2.811,3.081]$
& $-3.856^{*}$ \; $[-4.032,-3.672]$
& $ 0.183^{*}$ \; $[0.171,0.195]$
& $ 0.543^{*}$ \; $[0.503,0.584]$ \\

Dom 
& $ 2.947^{*}$ \; $[2.811,3.081]$
& $ 1.789^{*}$ \; $[1.689,1.880]$
& $-3.137^{*}$ \; $[-3.224,-3.054]$
& $ 0.543^{*}$ \; $[0.503,0.584]$ \\

RC
& $ 2.947^{*}$ \; $[2.811,3.081]$
& $ 1.789^{*}$ \; $[1.689,1.880]$
& $ 0.183^{*}$ \; $[0.171,0.195]$
& $-4.444^{*}$ \; $[-4.562,-4.325]$ \\

\midrule

\multicolumn{5}{l}{\textbf{Panel C: Nonparametric $-$ MNL Berry}} \\[2pt]

Pepsi
& $ 0.546^{*}$ \; $[0.223,1.052]$
& $-0.278$ \; $[-0.419,0.104]$
& $ 0.108$ \; $[-0.057,0.305]$
& $-0.247^{*}$ \; $[-0.526,-0.086]$ \\

Coke Classic
& $-0.717^{*}$ \; $[-0.989,-0.330]$
& $-0.928^{*}$ \; $[-1.477,-0.774]$
& $ 0.116$ \; $[-0.085,0.316]$
& $ 0.212$ \; $[-0.156,0.442]$ \\

Dom 
& $-1.803^{*}$ \; $[-2.314,-1.321]$
& $ 0.594^{*}$ \; $[0.413,1.092]$
& $-0.282^{*}$ \; $[-0.635,-0.008]$
& $-0.151$ \; $[-0.540,0.106]$ \\

RC
& $-0.728^{*}$ \; $[-1.220,-0.033]$
& $ 1.616^{*}$ \; $[1.004,1.909]$
& $ 0.308^{*}$ \; $[0.004,0.653]$
& $ 0.766^{*}$ \; $[0.203,1.154]$ \\

\bottomrule
\end{tabular}

\vspace{0.5em}
\begin{minipage}{\linewidth}
\footnotesize
\textit{Notes:} Entries report point estimates with the $2.5$th and $97.5$th percentiles of the bootstrap distribution in brackets for Panel A and C, while Panel B reports the actual $95\%$ confidence intervals of the \textit{MNL Berry} elasticities using Delta Method. These percentile ranges are reported as descriptive measures of bootstrap variability and are not interpreted as confidence intervals or formal inference. In Panels A and B, \(^{*}\) indicates that zero is not contained in the reported percentile range. In Panel C, the percentile ranges are obtained from the paired bootstrap distribution of the difference between the Nonparametric and \textit{MNL Berry} estimates, and \(^{*}\) indicates that zero is not contained in this range.
\end{minipage}
\end{sidewaystable}

Appendix~\ref{app extra} reports the elasticities obtained without the control-function correction term in Table~\ref{tab:dnn_uncorrected}. Without it, Pepsi’s own-price elasticity is positive and all its cross-price elasticities are negative, illustrating the practical importance of the correction.

\begin{figure}[H]
    \centering
        \caption{Heterogeneity Analysis Using Coke's Conditional Own-Price Elasticity }
    \label{fig:het_analysis}
    \begin{subfigure}[t]{0.48\textwidth}
        \centering
        \includegraphics[width=\textwidth]{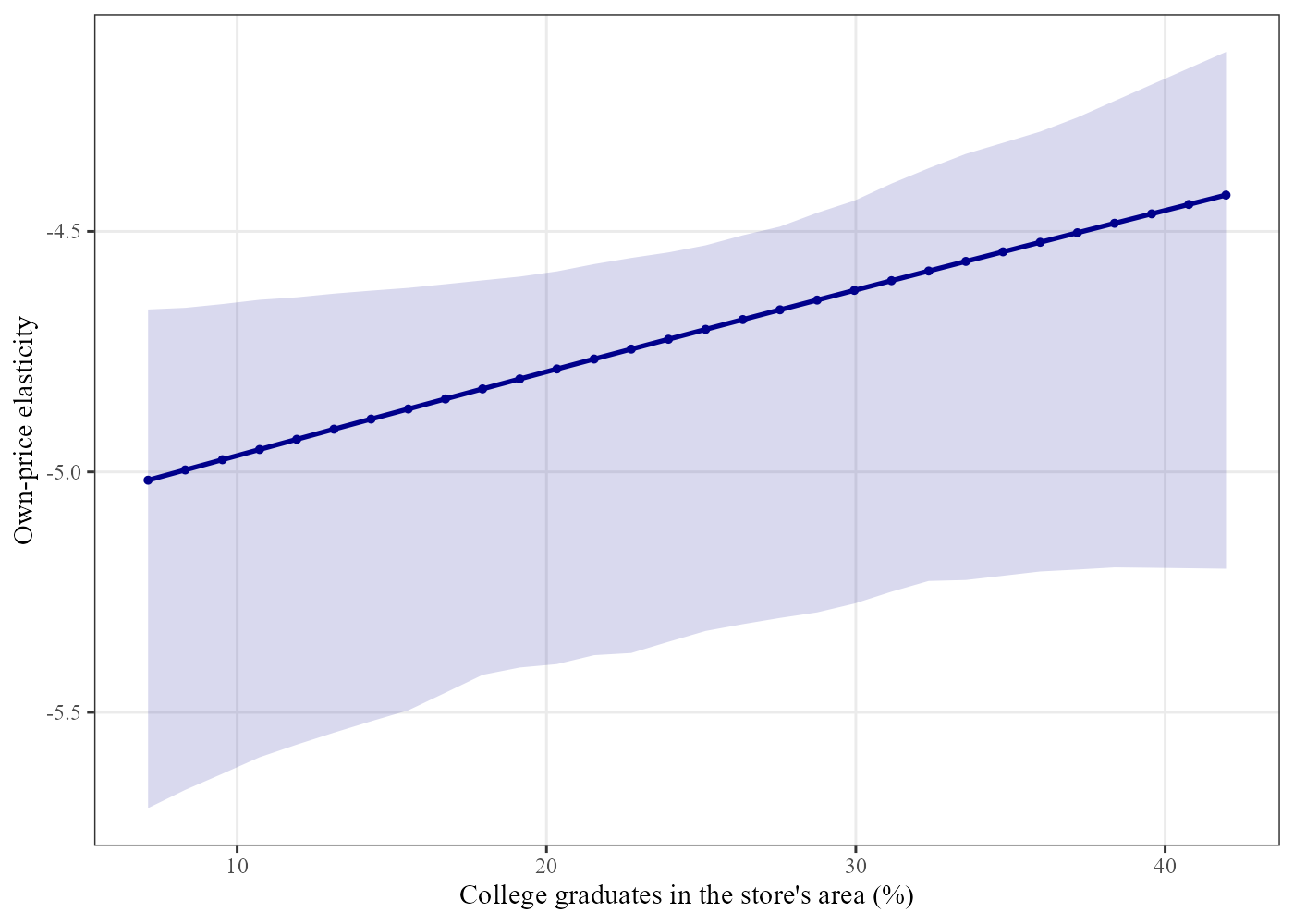}
        \caption{Elasticity by \% of College Graduates.}
        \label{fig:elast_educ}
    \end{subfigure}
    \hfill
    \begin{subfigure}[t]{0.48\textwidth}
        \centering
        \includegraphics[width=\textwidth]{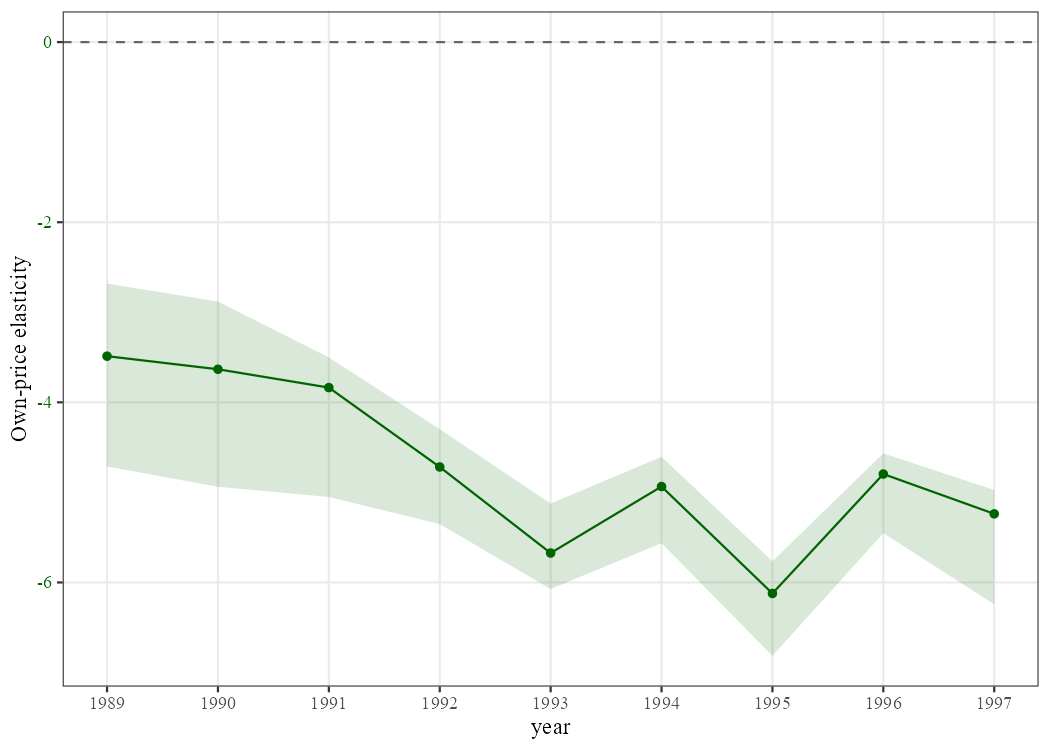}
        \caption{Elasticity Across Time.}
        \label{fig:elast_time}
    \end{subfigure}
\begin{minipage}{\textwidth}
\footnotesize
\textit{Notes:} Solid lines are point estimates of Coke's conditional own-price
elasticity; shaded areas are the 2.5th and 97.5th percentiles of 500 bootstrap
replications that resample stores (with all their weeks) and re-estimate the first
stage and the network. Panel (a): for each value of the share of college graduates
(5th--95th percentile across stores), the elasticity is evaluated at every observed
store-week with only that share changed, and then averaged. Panel (b): elasticities
evaluated at the observed store-weeks and averaged within each calendar year.
\end{minipage}
\end{figure}

The previous results concern the average elasticity. However, because my method identifies the conditional elasticity, it also allows me to study how elasticities vary with the covariates. 
Figure \ref{fig:het_analysis} presents two different heterogeneity analyses: Figure \ref{fig:elast_educ} shows how the own-price elasticity of Coke changes for different percentages of college graduates in the store´s area. It is obtained by setting the share of college graduates to each value of a grid in every observed store-week, keeping all other inputs as observed, and averaging the resulting elasticities. We observe that demand becomes less elastic as the share of college graduates increases. It is consistent with economic theory: since college graduates tend to earn higher wages, a higher share of graduates can imply higher incomes among the store’s customers even at a given median income, and higher-income consumers are typically less price sensitive. Education may also capture other differences, such as brand loyalty or shopping habits, that reduce price sensitivity.

Figure~\ref{fig:elast_time} shows how Coke’s average own-price elasticity evolves over time. For each year, I evaluate the conditional elasticity at the covariate values observed for each store and average across stores. Demand becomes steadily more elastic between 1989 and 1993, with the elasticity moving from about $-3.5$ to about $-5.7$, and then fluctuates between roughly $-5$ and $-6$ in the following years.

\raggedbottom

\section{Conclusion} \label{Conclusions}
Elasticities are central objects in empirical economics, measuring the percentage response of
an outcome to marginal changes in a covariate. Existing nonparametric identification results
for elasticities and average derivatives with endogenous regressors rely on restrictions, such
as a scalar endogenous variable, monotonicity in a scalar unobservable, or demand-index
structures, that are difficult to justify in multi-product demand settings. The main example in this paper is the matrix of own- and cross-price elasticities, but this method could be applied to other kinds of elasticities.

This paper establishes nonparametric identification of the conditional expectation of
structural elasticities with a vector of endogenous regressors. The result does not rely on
parametric restrictions on the structural demand function, allows for multidimensional
unobserved heterogeneity, and does not require monotonicity or index restrictions. Instead,
identification relies on a control function obtained from an additively separable reduced-form
price equation, in which the instruments shift the location of prices but do not interact with
the unobserved price shocks, together with rank, differentiability and positivity conditions.
Under these conditions, the full matrix of conditional expected elasticities is identified from
derivatives of observable conditional expectations, without plugging an estimated control
function into the demand equation.

I propose an estimator based on a multi-output sparse deep neural network. This choice is
motivated by the fact that demand functions are typically nonlinear and nonadditive, and that
industrial organization applications often require a large number of controls in addition to
prices. The $\ell_1$-norm constraint on the network is what allows me to derive convergence
rates not only for the fitted function but also for its gradient. Building on
\citet{wu2024sparse}, I extend their results to multi-output networks and obtain, when the
regression function belongs to the network class and the data are i.i.d., a rate of
$\widetilde{\mathcal O}(M^{-1/4})$ for the mean integrated squared error of the elasticities,
that is, an $L_2$ rate of $M^{-1/8}$ up to logarithmic factors. I also relax the i.i.d.
assumption and allow for $\beta$-mixing dependence: under stretched-exponential mixing, the
rate coincides with the i.i.d. rate up to logarithmic factors, while under polynomial mixing
it is slower. To the best of my knowledge, this is the first paper to derive a convergence
rate for a nonparametric elasticity estimator based on a multi-output sparse DNN with
endogenous regressors.

The Monte Carlo simulations show that the method recovers the true elasticities in a range of
data-generating processes that mimic my application, including a linear log-log model and
multinomial and nested logit models. Parametric benchmarks perform well when correctly
specified but remain biased under misspecification, whereas the nonparametric estimator of the
average elasticities has a small bias in all designs. Moreover, the error of the estimated
conditional elasticity function, measured by the Frobenius norm, declines steadily as the sample
size grows, at a pace consistent with my theoretical upper bound, and the results are very
similar with independent and with serially dependent shocks. In Appendix~\ref{app:addmc}, I show that the
method performs comparably to the sieve estimator of \citet{compiani2022market} when the latter's
index restriction holds, and substantially better when it is violated. I also report simulation
evidence that the block-bootstrap percentile ranges have coverage close to the nominal level,
which supports their use as a descriptive measure of the variability of the estimates.

Finally, I apply the method to the Dominick's Finer Foods scanner data to estimate the matrix
of within-category price elasticities for Coke, Pepsi, Royal Crown and Dominick's private-label
cola. Relative to a multinomial logit with linear utility, the nonparametric estimates differ
in most entries by amounts that are large relative to their bootstrap variability, in
particular for the responses to changes in the prices of the national brands. A possible
explanation is the independence of irrelevant alternatives imposed by the logit, which
restricts substitution patterns. I also illustrate the heterogeneity analysis enabled by the
method, showing how Coke's own-price elasticity varies with the share of college graduates in
the store's area and over time.

Several extensions remain for future research. First, valid inference requires faster
nuisance rates or higher-order orthogonal moments. Second, relaxing the additive separability
of the price equation would accommodate pricing models in which cost shifters interact with
demand unobservables. Third, the analysis could be extended to settings where the number of
products grows with the sample size, which my companion paper addresses by combining these
estimates with a nested logit structure.

\begin{appendix}

\section{Proof Section~\ref{The Model}:}\label{Proofs}

\subsection{Proof of Theorem~\ref{thm:Id_beta}}
\begin{proof}
For simplicity we omit the subscript $m$ and bold symbols in the proof. Fix $(x,z,p)$ in the
support of $(X,Z,P)$. Under Assumption~\ref{ass:price add}, the argument following
Assumption~\ref{ass:endog_struct} shows that the control function is
$V=v(X,Z,P)=P-g(X,Z)$, so Assumption~\ref{ass:endog_struct} holds. Then, by
\eqref{eq:struct_demand} and Assumption~\ref{ass:endog_struct},
\begin{align*}
h_j(x,z,p)
&=
\int \log\phi_j(x,p,\xi)\, f_{\xi\mid X,Z,P}(\xi\mid x,z,p)\,d\xi\\
&=
\int \log\phi_j(x,p,\xi)\, f_{\xi\mid X,V}\bigl(\xi\mid x, v(x,z,p)\bigr)\,d\xi.
\end{align*}
To lighten notation, we write
$f(\xi):=f_{\xi\mid X,V}\bigl(\xi\mid x,v(x,z,p)\bigr)$ and
$\partial_v f(\xi)$ for the gradient of $f_{\xi\mid X,V}(\xi\mid x,\cdot)$
evaluated at $v(x,z,p)$.

Define
\[
\underbrace{\gamma_j(x,z,p)}_{J\times 1}
:=
\int \log\phi_j(x,p,\xi)\,
\underbrace{\partial_v f(\xi)}_{J\times 1}\,d\xi.
\]

Taking the partial derivative of $h_j(x,z,p)$ with respect to $p$ (holding $(x,z)$ fixed), and
passing the derivative under the integral sign by Assumptions~\ref{ass: diff}
and~\ref{ass:positivity}, yields
\begin{align}\label{eq:dp_h_proof}
\underbrace{\partial_{p} h_j(x,z,p)}_{J\times 1}
&=
\int \partial_p\log\phi_j(x,p,\xi)\, f(\xi)\,d\xi
+
\int \log\phi_j(x,p,\xi)\,\partial_p f(\xi)\,d\xi\notag\\
&=
\mathbb{E}\bigl[\partial_p\log\phi_j(X,P,\xi)\mid X=x,\;Z=z,\;P=p\bigr]\notag\\
&\quad +
\int \log\phi_j(x,p,\xi)\,
\underbrace{\partial_p v(x,z,p)}_{J\times J}\,
\partial_v f(\xi)\,d\xi\notag\\
&=
\mathbb{E}\bigl[\partial_p\log\phi_j(X,P,\xi)\mid X=x,\;Z=z,\;P=p\bigr]
+\gamma_j(x,z,p).
\end{align}

Notice that the last equality comes from the fact that $v(x,z,p)=p-g(x,z)$, so that
$\partial_p v(x,z,p)=I_J$.

Next, take the partial derivative with respect to $z$ (holding $(x,p)$ fixed). Since
$\phi_j(x,p,\xi)$ does not depend on $z$,
\begin{align*}
\underbrace{\partial_z h_j(x,z,p)}_{D_z\times 1}
&=
\int \log\phi_j(x,p,\xi)\,
\partial_z f_{\xi\mid X,V}\bigl(\xi\mid x, v(x,z,p)\bigr)\,d\xi\\
&=
\int \log\phi_j(x,p,\xi)\,
\underbrace{\partial_z v(x,z,p)}_{D_z\times J}\,
\underbrace{\partial_v f_{\xi\mid X,V}\bigl(\xi\mid x, v(x,z,p)\bigr)}_{J\times 1}\,d\xi\\
&=
-\,\partial_z g(x,z)\,\gamma_j(x,z,p),
\end{align*}
where the last equality comes from the fact that $\partial_z v(x,z,p)=-\partial_z g(x,z)$.
Premultiplying by $\partial_z g(x,z)^\top$ and solving for $\gamma_j(x,z,p)$, which is possible
because $Q(x,z)=\partial_z g(x,z)^\top\partial_z g(x,z)$ is invertible by
Assumption~\ref{ass:rank}, gives
\[
\gamma_j(x,z,p)
=
-\,Q(x,z)^{-1}\,
\underbrace{\partial_z g(x,z)^\top}_{J\times D_z}\,
\partial_z h_j(x,z,p).
\]
Substituting this expression into \eqref{eq:dp_h_proof} yields
\begin{equation}\label{eq:dlogphi_solved}
\begin{aligned}
&\mathbb{E}\bigl[\partial_p\log\phi_j(X,P,\xi)\mid X=x,\;Z=z,\;P=p\bigr]\\
&\qquad=
\partial_p h_j(x,z,p)
+
Q(x,z)^{-1}\partial_z g(x,z)^\top\partial_z h_j(x,z,p).
\end{aligned}
\end{equation}

Now, since $p_k$ is fixed when conditioning on $P=p$, multiplying the $k$-th entry of the
left-hand side of \eqref{eq:dlogphi_solved} by $p_k$ gives

\begin{align*}
&p_k\,
\mathbb{E}\left[\frac{\partial\log\phi_j(X,P,\xi)}{\partial P_k}
\,\Bigg|\, X=x,\;Z=z,\;P=p\right]\\
&\qquad=
\mathbb{E}\bigl[\epsilon_{jk}(X,P,\xi)\mid X=x,\;Z=z,\;P=p\bigr]\\
&\qquad=
\tilde\epsilon_{jk}(x,z,p).
\end{align*}
Hence, the $j$-th row of $\tilde{\boldsymbol\epsilon}(x,z,p)$ is the transpose of the
right-hand side of \eqref{eq:dlogphi_solved} multiplied by $\operatorname{diag}(p)$.
Transposing, using the symmetry of $Q(x,z)$, and stacking over $j=1,\ldots,J$, where
$\partial_p h_j$ and $\partial_z h_j$ are the $j$-th columns of $\partial_p h$ and
$\partial_z h$, we obtain
\[
\tilde{\boldsymbol\epsilon}(x,z,p)
=
\Bigl(\partial_p h(x,z,p)^\top
+\partial_z h(x,z,p)^\top\,\partial_z g(x,z)\,Q(x,z)^{-1}\Bigr)
\operatorname{diag}(p),
\]
which is \eqref{eq:id_formula}. Since all the terms on the right-hand side depend only on the
distribution of the observables, the conditional elasticity matrix is identified.

Finally, taking expectations of $\tilde{\boldsymbol\epsilon}(X,Z,P)$ and using the law of
iterated expectations,
\[
\overline{\boldsymbol\epsilon}
=
\mathbb E\bigl[\tilde{\boldsymbol\epsilon}(X,Z,P)\bigr]
=
\mathbb E\Bigl[\mathbb E\bigl[\boldsymbol\epsilon(X,P,\xi)\mid X,Z,P\bigr]\Bigr]
=
\mathbb E\bigl[\boldsymbol\epsilon(X,P,\xi)\bigr],
\]
provided the elasticity is integrable, which gives the second part of the theorem.

\end{proof}

\section{Proof Section~\ref{estimation}}\label{Proofs 3}
\subsection{Proof of Lemma 3.1}
\begin{proof}

Define
\[
    L(h)
    :=
    \mathbb E
    \left[
        \norm{Y-h(W)}{2}^{2}
    \right],
    \qquad
    \widehat L(h)
    :=
    \frac{1}{M}
    \sum_{m=1}^{M}
    \norm{Y_m-h(W_m)}{2}^{2}.
\]
We first show that the excess risk equals the integrated squared error.
Since
\[
    Y=h_0(W)+\zeta
    \qquad\text{and}\qquad
    \mathbb E[\zeta\mid W]=0,
\]
it follows that
\begin{align*}
    L(h)-L(h_0)
    &=
    \mathbb E
    \left[
        \norm{h_0(W)+\zeta-h(W)}{2}^{2}
        -
        \norm{\zeta}{2}^{2}
    \right]
    \\
    &=
    \mathbb E
    \left[
        \norm{h(W)-h_0(W)}{2}^{2}
    \right]
    -
    2\mathbb E
    \left[
        \left\langle
            h(W)-h_0(W),\zeta
        \right\rangle
    \right]
    \\
    &=
    \norm{h-h_0}{L^2}^{2}.
\end{align*}
Consequently,
\[
    \norm{\widehat h-h_0}{L^2}^{2}
    =
    L(\widehat h)-L(h_0).
\]
Adding and subtracting the empirical risks gives
\begin{align*}
    \norm{\widehat h-h_0}{L^2}^{2}
    &=
    \left[
        L(\widehat h)-\widehat L(\widehat h)
    \right]
    +
    \left[
        \widehat L(\widehat h)-\widehat L(h_0)
    \right]
    +
    \left[
        \widehat L(h_0)-L(h_0)
    \right].
\end{align*}
Since $h_0\in\mathcal H_r$ and $\widehat h$ is a global minimizer of
the empirical risk,
\[
    \widehat L(\widehat h)-\widehat L(h_0)\leq 0.
\]
Therefore,
\begin{align*}
    \norm{\widehat h-h_0}{L^2}^{2}
    \leq
    \left[
        L(\widehat h)-\widehat L(\widehat h)
    \right]
    +
    \left[
        \widehat L(h_0)-L(h_0)
    \right].
\end{align*}
Taking expectations with respect to $\mathbb D$,
\begin{align}
    \mathbb E_{\mathbb D}
    \left[
        \norm{\widehat h-h_0}{L^2}^{2}
    \right]
    &\leq
    \mathbb E_{\mathbb D}
    \left[
        L(\widehat h)-\widehat L(\widehat h)
    \right]
    \nonumber\\
    &\leq
    \mathbb E_{\mathbb D}
    \left[
        \sup_{h\in\mathcal H_r}
        \left\{
            L(h)-\widehat L(h)
        \right\}
    \right].
    \label{eq:mixing-risk-reduction}
\end{align}

To handle the dependence in the sample, we use a blocking argument. Fix an integer block length
\[
    a\in\left\{1,\ldots,
    \left\lfloor\frac{M}{2}\right\rfloor\right\}.
\]
For simplicity, we present the blocking argument for $M=2a\mu$, where
\[
    \mu=\frac{M}{2a}.
\]
When $M$ is not divisible by $2a$, we instead take
\[
    \mu=\left\lfloor\frac{M}{2a}\right\rfloor.
\]
The remaining fewer than $2a$ observations contribute a term of order
$a/M$, which does not affect any of the convergence rates derived below.
Thus, for the blocking argument, the sample is divided into $2\mu$
consecutive blocks of length $a$, of which $\mu$ alternating blocks are
retained in each of the odd- and even-block subsequences.
Define the squared-error loss
\[
    \ell_h(D_m)
    :=
    \norm{Y_m-h(W_m)}{2}^{2}.
\]

For $j=1,\ldots,\mu$, define the odd and even blocks by
\[
    U_j
    :=
    \left(
        D_{2(j-1)a+1},
        \ldots,
        D_{(2j-1)a}
    \right)
\]
and
\[
    V_j
    :=
    \left(
        D_{(2j-1)a+1},
        \ldots,
        D_{2ja}
    \right).
\]
 For a generic block
\[
    u=(d_1,\ldots,d_a),
\]
define the block-average loss as
\[
    \overline\ell_h(u)
    :=
    \frac{1}{a}
    \sum_{s=1}^{a}\ell_h(d_s).
\]

We now express the empirical risk using the odd and even blocks. Define
\[
    \widehat L_U(h)
    :=
    \frac{1}{\mu}
    \sum_{j=1}^{\mu}
    \overline\ell_h(U_j),
    \qquad
    \widehat L_V(h)
    :=
    \frac{1}{\mu}
    \sum_{j=1}^{\mu}
    \overline\ell_h(V_j).
\]
Since $M=2a\mu$,
\[
    \widehat L(h)
    =
    \frac{1}{2}\widehat L_U(h)
    +
    \frac{1}{2}\widehat L_V(h).
\]
It follows that
\begin{align*}
    L(h)-\widehat L(h)
    &=
    \frac{1}{2}
    \left[
        L(h)-\widehat L_U(h)
    \right]
    +
    \frac{1}{2}
    \left[
        L(h)-\widehat L_V(h)
    \right].
\end{align*}
Therefore,
\begin{align*}
    \sup_{h\in\mathcal H_r}
    \left\{
        L(h)-\widehat L(h)
    \right\}
    &\leq
    \frac{1}{2}
    \sup_{h\in\mathcal H_r}
    \left\{
        L(h)-\widehat L_U(h)
    \right\}
    \\
    &\quad+
    \frac{1}{2}
    \sup_{h\in\mathcal H_r}
    \left\{
        L(h)-\widehat L_V(h)
    \right\}.
\end{align*}
By strict stationarity, the odd and even block sequences have the same distribution. Thus,
\begin{align}
    \mathbb E_{\mathbb D}
    \left[
        \sup_{h\in\mathcal H_r}
        \left\{
            L(h)-\widehat L(h)
        \right\}
    \right]
    \leq
    \mathbb E_{\mathbb D}
    \left[
        \sup_{h\in\mathcal H_r}
        \left\{
            L(h)-\widehat L_U(h)
        \right\}
    \right].
    \label{eq:odd-block-reduction}
\end{align}
Define
\[
    \Phi(U_1,\ldots,U_\mu)
    :=
    \sup_{h\in\mathcal H_r}
    \left\{
        L(h)
        -
        \frac{1}{\mu}
        \sum_{j=1}^{\mu}
        \overline\ell_h(U_j)
    \right\}.
\]
By Assumption 3.3,
\[
    0\leq\ell_h(D_m)\leq B^2,
\]
and hence
\[
    |\Phi(U_1,\ldots,U_\mu)|\leq B^2.
\]
By Berbee's coupling lemma \citep{ber1979random}, there exist mutually independent blocks
$\widetilde U_1,\ldots,\widetilde U_\mu$, with each $\widetilde U_j$
having the same distribution as $U_j$, such that
\begin{align*}
    \mathbb P\left(
        (U_1,\ldots,U_\mu)
        \neq
        (\widetilde U_1,\ldots,\widetilde U_\mu)
    \right)
    \leq
    (\mu-1)\beta(a).
\end{align*}
Since $|\Phi|\leq B^2$, we have
\begin{align*}
&
\left|
\mathbb E[\Phi(U_1,\ldots,U_\mu)]
-
\mathbb E[\Phi(\widetilde U_1,\ldots,\widetilde U_\mu)]
\right|
\\
&\leq
\mathbb E
\left[
    \left|
        \Phi(U_1,\ldots,U_\mu)
        -
        \Phi(\widetilde U_1,\ldots,\widetilde U_\mu)
    \right|
    \mathbbm{1}
    \left\{
        (U_1,\ldots,U_\mu)
        \neq
        (\widetilde U_1,\ldots,\widetilde U_\mu)
    \right\}
\right]
\\
&\leq
2B^2
\mathbb P\left(
    (U_1,\ldots,U_\mu)
    \neq
    (\widetilde U_1,\ldots,\widetilde U_\mu)
\right)
\\
&\leq
2B^2(\mu-1)\beta(a).
\end{align*}
Therefore,
\begin{align}
\mathbb E[\Phi(U_1,\ldots,U_\mu)]
\leq
\mathbb E
\left[
    \Phi(\widetilde U_1,\ldots,\widetilde U_\mu)
\right]
+
2B^2(\mu-1)\beta(a).
\label{eq:coupling-bound}
\end{align}
It remains to control the first term on the right-hand side of
\eqref{eq:coupling-bound}. Let $\widetilde U_1',\ldots,\widetilde U_\mu'$ be an independent
copy of $\widetilde U_1,\ldots,\widetilde U_\mu$, and define
\[
    \overline{\mathcal L}_{r,a}
    :=
    \left\{
        u\mapsto\overline\ell_h(u):
        h\in\mathcal H_r
    \right\}
\]
and its block Rademacher complexity by
\[
    \mathcal R_{\mu}
    \left(\overline{\mathcal L}_{r,a}\right)
    :=
    \mathbb E_{\widetilde U,\varepsilon}
    \left[
        \sup_{h\in\mathcal H_r}
        \frac{1}{\mu}
        \sum_{j=1}^{\mu}
        \varepsilon_j
        \overline\ell_h(\widetilde U_j)
    \right],
\]
where $\varepsilon_1,\ldots,\varepsilon_\mu$ are independent Rademacher
random  variables. Then, since the process is stationary,
\[
    L(h)
    =
    \mathbb E_{\widetilde U_j'}
    \left[
        \overline\ell_h(\widetilde U_j')
    \right].
\]
Therefore,
\begin{align*}
&
\mathbb E_{\widetilde U}
\left[
    \sup_{h\in\mathcal H_r}
    \left(
        L(h)
        -
        \frac{1}{\mu}
        \sum_{j=1}^{\mu}
        \overline\ell_h(\widetilde U_j)
    \right)
\right]
\\
&=
\mathbb E_{\widetilde U}
\left[
    \sup_{\overline\ell\in\overline{\mathcal L}_{r,a}}
    \mathbb E_{\widetilde U'}
    \left[
        \frac{1}{\mu}
        \sum_{j=1}^{\mu}
        \left(
            \overline\ell(\widetilde U_j')
            -
            \overline\ell(\widetilde U_j)
        \right)
    \right]
\right]
\\
&\leq
\mathbb E_{\widetilde U}
\mathbb E_{\widetilde U'}
\left[
    \sup_{\overline\ell\in\overline{\mathcal L}_{r,a}}
    \frac{1}{\mu}
    \sum_{j=1}^{\mu}
    \left(
        \overline\ell(\widetilde U_j')
        -
        \overline\ell(\widetilde U_j)
    \right)
\right]
\\
&=
\mathbb E_{\widetilde U}
\mathbb E_{\widetilde U'}
\mathbb E_{\varepsilon}
\left[
    \sup_{\overline\ell\in\overline{\mathcal L}_{r,a}}
    \frac{1}{\mu}
    \sum_{j=1}^{\mu}
    \varepsilon_j
    \left(
        \overline\ell(\widetilde U_j')
        -
        \overline\ell(\widetilde U_j)
    \right)
\right]
\\
&\leq
\mathbb E_{\widetilde U'}
\mathbb E_{\varepsilon}
\left[
    \sup_{\overline\ell\in\overline{\mathcal L}_{r,a}}
    \frac{1}{\mu}
    \sum_{j=1}^{\mu}
    \varepsilon_j
    \overline\ell(\widetilde U_j')
\right]
\\
&\quad+
\mathbb E_{\widetilde U}
\mathbb E_{\varepsilon}
\left[
    \sup_{\overline\ell\in\overline{\mathcal L}_{r,a}}
    \frac{1}{\mu}
    \sum_{j=1}^{\mu}
    (-\varepsilon_j)
    \overline\ell(\widetilde U_j)
\right]
\\
&=
2\mathcal R_{\mu}
\left(
    \overline{\mathcal L}_{r,a}
\right).
\end{align*}
The equality introducing the Rademacher variables follows because the
pairs $(\widetilde U_j,\widetilde U_j')$ are independent and exchangeable.
Moreover, $-\varepsilon_j$ has the same distribution as $\varepsilon_j$,
and $\widetilde U_j'$ has the same distribution as $\widetilde U_j$.
Combining this bound with the coupling step gives
\begin{align}
    \mathbb E_{\mathbb D}
    \left[
        \norm{\widehat h-h_0}{L^2}^{2}
    \right]
    \leq
    2\mathcal R_{\mu}
    \left(
        \overline{\mathcal L}_{r,a}
    \right)
    +
    2B^2(\mu-1)\beta(a).
    \label{eq:mise-block-loss}
\end{align}
It remains to relate $\mathcal R_\mu(\overline{\mathcal L}_{r,a})$ to the complexity of the
network class. Write $\widetilde U_i=(\widetilde D_{i1},\ldots,\widetilde D_{ia})$, with
$\widetilde D_{is}=(\widetilde W_{is},\widetilde Y_{is})$. Since the
supremum of an average is at most the average of the suprema, and by strict stationarity,
\[
    \mathcal R_\mu\left(\overline{\mathcal L}_{r,a}\right)
    \le
    \frac{1}{a}\sum_{s=1}^{a}
    \mathbb E\left[\sup_{h\in\mathcal H_r}\frac{1}{\mu}\sum_{i=1}^{\mu}
    \varepsilon_i\,\ell_h(\widetilde D_{is})\right]
    =
    \mathbb E\left[\sup_{h\in\mathcal H_r}\frac{1}{\mu}\sum_{i=1}^{\mu}
    \varepsilon_i\,\ell_h(\widetilde D_{i1})\right],
\]
where $\widetilde D_{11},\ldots,\widetilde D_{\mu 1}$ are independent, each with the
distribution of $D_1$. The squared loss decomposes across outputs as
$\ell_h(D)=\sum_{j=1}^J\varphi_j\bigl(h^{(j)}(W)\bigr)$, with
$\varphi_j(t)=(Y^{(j)}-t)^2$, and by Assumption~3.3 each $\varphi_j$ is
$2b_0$-Lipschitz on the relevant range. Bounding the supremum of a sum by the sum of suprema
and applying the scalar contraction inequality to each output,
\[
    \mathcal R_\mu\left(\overline{\mathcal L}_{r,a}\right)
    \le
    2b_0\sum_{j=1}^J\mathcal R_\mu\bigl(\mathcal H_r^{(j)}\bigr),
    \qquad
    \mathcal R_\mu\bigl(\mathcal H_r^{(j)}\bigr)
    :=
    \mathbb E\left[\sup_{h\in\mathcal H_r}\frac{1}{\mu}\sum_{i=1}^{\mu}
    \varepsilon_i\,h^{(j)}(\widetilde W_{i1})\right].
\]
Substituting into \eqref{eq:mise-block-loss} yields
\[
    \mathbb E_{\mathbb D}\left[\norm{\widehat h-h_0}{L^2}^{2}\right]
    \le
    4b_0\sum_{j=1}^J\mathcal R_\mu\bigl(\mathcal H_r^{(j)}\bigr)
    +2B^2(\mu-1)\beta(a),
\]
which proves the result.

\end{proof}
\subsection{Proof of Lemma~3.2}
\begin{proof}
By Lemma~3.1,
\[
    \mathbb E_{\mathbb D}\left[\norm{\widehat h-h_0}{L^2}^{2}\right]
    \leq
    4b_0\sum_{j=1}^J\mathcal R_\mu\bigl(\mathcal H_r^{(j)}\bigr)
    +2B^2(\mu-1)\beta(a),
\]
so it remains to bound each $\mathcal R_\mu(\mathcal H_r^{(j)})$.

For every $j$, $h^{(j)}$ is a scalar-output DNN with the same architecture as $h$ up to the
last layer, whose weights are $\theta_1,\ldots,\theta_{L-1}$ and the $j$-th row of $\theta_L$.
Since $\norm{\Theta}{1}\leq r$, these weights also satisfy the $\ell_1$ bound $r$. Therefore,
the scalar-output bound of Lemma~3.7 in \citet{wu2024sparse}, applied at sample size $\mu$,
holds for every $j$:
\begin{align}
    \mathcal R_\mu\bigl(\mathcal H_r^{(j)}\bigr)
    &\leq
    24r\left(\frac{r}{L-1}\right)^{L-1}
    \sqrt{\frac{2L\log(d_\Theta)}{\mu}}\notag\\
    &\quad\times\Bigg[1+\log\left(
    \frac{R_W(r/L)^L}{6r\sqrt{L}\left(r/(L-1)\right)^{L-1}\sqrt{2\log(d_\Theta)/\mu}}
    \right)\sqrt{\mathbb E\left[\norm{W}{\infty}^2\right]}\Bigg].
    \label{eq:wu-li-scalar}
\end{align}

Since the right-hand side of \eqref{eq:wu-li-scalar} does not depend on $j$, summing over the
$J$ outputs and multiplying by $4b_0$ gives
\begin{align*}
    4b_0\sum_{j=1}^J\mathcal R_\mu\bigl(\mathcal H_r^{(j)}\bigr)
    &\leq
    96\,b_0\,r\left(\frac{r}{L-1}\right)^{L-1}
    \sqrt{\frac{2J^2L\log(d_\Theta)}{\mu}}\\
    &\quad\times\Bigg[1+\log\left(
    \frac{R_W(r/L)^L}{6r\sqrt{L}\left(r/(L-1)\right)^{L-1}\sqrt{2\log(d_\Theta)/\mu}}
    \right)\\
    &\qquad\quad\times\sqrt{\mathbb E\left[\norm{W}{\infty}^2\right]}\Bigg]
    =
    \mathfrak R_J(\mu).
\end{align*}
Since $J$ is fixed by Assumption~3.2, the multi-output extension only affects
the constant through the factor $J$, and does not change the rate of convergence in $M$.
Combining with Lemma~3.1 gives the result.

\end{proof}
\subsection{Proof of Theorem 3.1}
\begin{proof}
In the i.i.d. case, the symmetrization argument in the proof of Lemma~3.1 applies directly to the full sample, without blocking, so the bound holds with $\mu$ replaced by $M$ and no mixing term.

For the stretched-exponential case,
\[
\mathfrak {R}_J(\mu_M)=\widetilde{\mathcal{O}}\left(\mu_M^{-\frac{1}{2}}\right),
\]
then we want the second term to be negligible relative to this rate, \textit{i.e.}
\[
\mu_M\beta(a_M)=o\left(\mu_M^{-\frac{1}{2}}\right).
\]
By assumption we have that,
\[
\beta(k)\le C_\beta\exp\left(-c_\beta k^\gamma\right),
\]
Then
\[
\beta(a_M)=C_\beta \exp\left(-c_\beta a_M^\gamma\right)
\]
Choose $a_M=\left\lceil (K\log M)^{1/\gamma}\right\rceil$ so that we are able to transform the exponential decay into polynomial decay
\[
\beta(a_M)\le C_\beta M^{-Kc_\beta}
\]
Using this choice of $a_M$ we know that
\[
\mu_M=\frac{M}{2a_M}\asymp\frac{M}{\left(\log(M)\right)^\frac{1}{\gamma}}.
\]
Therefore,
\[
\mu_M\beta(a_M)\le \frac{M}{\left(\log(M)\right)^\frac{1}{\gamma}}C_\beta M^{-Kc_\beta}
\]
Dividing both sides by $\mu_M^{-\frac{1}{2}}$ we get
\[
\frac{\mu_M\beta(a_M)}{\mu_M^{-\frac{1}{2}}}\le C_\beta M^{\frac{3}2-Kc_\beta}\log(M)^{-\frac{3}{2\gamma}}.
\]
Now choosing $K>3/(2c_\beta)$ implies
\[
    \mu_M\beta(a_M)
    =
    o(\mu_M^{-1/2}).
\]
Therefore
\[
    \mathbb E_{\mathbb D}
    \left[
        \norm{\widehat h-h_0}{L^2}^{2}
    \right]
    =
    \widetilde{\mathcal O}
    \left[
        \left(
            \frac{(\log M)^{1/\gamma}}{M}
        \right)^{1/2}
    \right].
\]

Similarly for polynomial mixing, let
\[
   a_M=\left\lceil M^{3/(2q+3)}\right\rceil.
\]
Then
\[
    \mu_M
    \asymp
    \frac{M}{a_M}
    \asymp
    M^{2q/(2q+3)}.
\]
Furthermore,
\[
    \mu_M\beta(a_M)
    \lesssim
    \frac{M}{a_M}a_M^{-q}
    =
    \frac{M}{a_M^{q+1}}
    \asymp
    M^{-q/(2q+3)}
    \asymp
    \mu_M^{-1/2}.
\]
Applying again the multi-output Rademacher complexity bound (Lemma~3.2 with $\mu=\mu_M$) yields
\[
    \mathbb E_{\mathbb D}
    \left[
        \norm{\widehat h-h_0}{L^2}^{2}
    \right]
    =
    \widetilde{\mathcal O}
    \left(
        M^{-q/(2q+3)}
    \right).
\]
\end{proof}

\subsection{Proof of Lemma 3.3}
\begin{proof}
    
For a vector- or matrix-valued function $F$, let
\[
    \|F\|_{L^2}^2
    :=
    \int_{\mathcal W}
    \|F(w)\|_F^2p_W(w)\,dw.
\]
Moreover, let
\[
    \Delta_w h
    :=
    \left(
        \Delta_w h^{(1)},\ldots,\Delta_w h^{(J)}
    \right)^\top.
\]

From the derivative bounds for the sparse DNN class, for any
$h\in\mathcal H_r$ (see Lemma 3.11 from \cite{wu2024sparse}),
\begin{align}
    \sup_{w\in\mathcal W}
    \|\partial_wh(w)\|_{1,1}
    &\leq
    J\left(\frac{r}{L}\right)^L,
    \label{eq:grad-bound-proof}
    \\
    \|\Delta_wh\|_{L^2}
    &\leq
    \sqrt{J}
    \left(\frac{r}{L}\right)^L
    \frac{L-2}{4}
    \max_{k\in\{2,\ldots,L-1\}}
    \left(\frac{r}{k}\right)^k.
    \label{eq:laplacian-bound-proof}
\end{align}

By Assumption 3.5, the boundary term in integration
by parts vanishes. Therefore,
\begin{align*}
\norm{\partial_w\hat h-\partial_w h_0}{L^2}^2
&=
\left\langle
    \Delta_w h_0-\Delta_w\hat h,
    \hat h-h_0
\right\rangle_{L^2}
\\
&\quad+
\left\langle
    (\partial_w h_0-\partial_w\hat h)^\top
    \partial_w\log p_W,
    \hat h-h_0
\right\rangle_{L^2}.
\end{align*}

We first bound the first term. By Cauchy--Schwarz and Young's inequality,
for any $\lambda>0$,
\begin{align*}
&
\left\langle
    \Delta_wh_0-\Delta_w\hat h,
    \hat h-h_0
\right\rangle_{L^2}
\\
&\leq
\frac{\sqrt{\lambda}}{2}
\|\Delta_wh_0-\Delta_w\hat h\|_{L^2}^2
+
\frac{1}{2\sqrt{\lambda}}
\|\hat h-h_0\|_{L^2}^2.
\end{align*}
Since $h_0,\hat h\in\mathcal H_r$, using
Equation~\eqref{eq:laplacian-bound-proof} gives
\begin{align*}
&
\left\langle
    \Delta_wh_0-\Delta_w\hat h,
    \hat h-h_0
\right\rangle_{L^2}
\\
&\leq
\sqrt{\lambda}\,
J\left(\frac{r}{L}\right)^{2L}
\frac{L^2}{8}
\max_{k\in\{2,\ldots,L-1\}}
\left(\frac{r}{k}\right)^{2k}
+
\frac{1}{2\sqrt{\lambda}}
\|\hat h-h_0\|_{L^2}^2,
\end{align*}
where we use $(L-2)^2\leq L^2$.

For the second term, using
$\|A\|_F\leq\|A\|_{1,1}$ and
Equation~\eqref{eq:grad-bound-proof},
\begin{align*}
&
\left\langle
    (\partial_wh_0-\partial_w\hat h)
    (\partial_w\log p_W),
    \hat h-h_0
\right\rangle_{L^2}
\\
&\leq
2J\left(\frac{r}{L}\right)^L
\int_{\mathcal W^\circ}
\|\partial_w\log p_W(w)\|_2
\|\hat h(w)-h_0(w)\|_2
p_W(w)\,dw.
\end{align*}

By Cauchy--Schwarz and Assumption 3.6,
\begin{align*}
&
\int_{\mathcal W^\circ}
\|\partial_w\log p_W(w)\|_2
\|\hat h(w)-h_0(w)\|_2
p_W(w)\,dw
\\
&\leq
\left(
    \mathbb E_W
    \|\partial_w\log p_W(W)\|_2^2
\right)^{1/2}
\|\hat h-h_0\|_{L^2}
\\
&\leq
b_1\|\hat h-h_0\|_{L^2}.
\end{align*}

Applying Young's inequality again,
\begin{align*}
&
\left\langle
    (\partial_wh_0-\partial_w\hat h)
    (\partial_w\log p_W),
    \hat h-h_0
\right\rangle_{L^2}
\\
&\leq
2\sqrt{\lambda}J^2
\left(\frac{r}{L}\right)^{2L}
+
\frac{b_1^2}{2\sqrt{\lambda}}
\|\hat h-h_0\|_{L^2}^2.
\end{align*}

Combining both bounds yields
\begin{align*}
\|\partial_w\hat h-\partial_wh_0\|_{L^2}^2
&\leq
\sqrt{\lambda}\,
J\left(\frac{r}{L}\right)^{2L}
\left[
    2J+
    \frac{L^2}{8}
    \max_{k\in\{2,\ldots,L-1\}}
    \left(\frac{r}{k}\right)^{2k}
\right]
\\
&\quad+
\frac{1+b_1^2}{2\sqrt{\lambda}}
\|\hat h-h_0\|_{L^2}^2.
\end{align*}

Finally, taking expectations with respect to the training sample
$\mathbb D$ gives the result.

\end{proof}

\subsection{Proof of Theorem 3.2}
\begin{proof}
From Lemma 3.3, and since $J$, $L$, $r$
and $b_1$ are fixed, there exist finite constants $K_1,K_2>0$ such that
\begin{align*}
\mathbb E_{\mathbb D}
\left[
    \norm{\partial_w\hat h-\partial_wh_0}{L^2}^2
\right]
\leq
K_1\sqrt{\lambda}
+
\frac{K_2}{\sqrt{\lambda}}
\mathbb E_{\mathbb D}
\left[
    \norm{\hat h-h_0}{L^2}^2
\right].
\end{align*}
Denote
\[
    \rho_M
    :=
    \mathbb E_{\mathbb D}
    \left[
        \norm{\hat h-h_0}{L^2}^2
    \right].
\]
Choosing $\lambda\asymp \rho_M$ gives
\[
    \mathbb E_{\mathbb D}
    \left[
        \norm{\partial_w\hat h-\partial_wh_0}{L^2}^2
    \right]
    =
    \widetilde{\mathcal O}\left(\rho_M^{1/2}\right).
\]
Since $\rho_M=\widetilde{\mathcal O}(\mu_M^{-1/2})$ by Theorem 3.1, the result follows in each of
the regimes (i)--(iii).

\end{proof}

\subsection{Proof of Theorem \ref{thm: rate elast}}
\begin{proof}
Define $\widehat Q:=\partial_z\widehat g^\top\partial_z\widehat g$ and
$Q_0:=\partial_z g_0^\top\partial_z g_0$. By Theorem~\ref{thm:Id_beta},
\[
    \widehat\epsilon
    =
    \Bigl(\partial_p\widehat h^\top
    +\partial_z\widehat h^\top\partial_z\widehat g\,\widehat Q^{-1}\Bigr)\operatorname{diag}(p),
    \qquad
    \epsilon_0
    =
    \Bigl(\partial_p h_0^\top
    +\partial_z h_0^\top\partial_z g_0\,Q_0^{-1}\Bigr)\operatorname{diag}(p).
\]
Since $\norm{A\operatorname{diag}(p)}{F}\le\max_k|p_k|\,\norm{A}{F}$, $|p_k|\le R_W$
(Assumption~\ref{ass: bounded inputs}), and the Frobenius norm is invariant to transposition,
\begin{align*}
    \norm{\widehat\epsilon-\epsilon_0}{L^2}
    &\le
    R_W\left(
        \norm{\partial_p\widehat h-\partial_p h_0}{L^2}
        +
        \norm{\partial_z\widehat h^\top\partial_z\widehat g\,\widehat Q^{-1}
        -\partial_z h_0^\top\partial_z g_0\,Q_0^{-1}}{L^2}
    \right)\\
    &\le
    R_W\Biggl(
        \norm{\partial_p\widehat h-\partial_p h_0}{L^2}
        +
        \underbrace{\norm{\left(\partial_z\widehat h^\top\partial_z\widehat g
        -\partial_z h_0^\top\partial_z g_0\right)\widehat Q^{-1}}{L^2}}_{(I)}
        +\\
        & \qquad \qquad +\underbrace{\norm{\partial_z h_0^\top\partial_z g_0
        \left(\widehat Q^{-1}-Q_0^{-1}\right)}{L^2}}_{(II)}
    \Biggr),
\end{align*}
where the second inequality adds and subtracts $\partial_z h_0^\top\partial_z g_0\,\widehat Q^{-1}$.

Focusing on $(I)$, adding and subtracting $\partial_z h_0^\top\partial_z\widehat g$,
\[
    \partial_z\widehat h^\top\partial_z\widehat g
    -\partial_z h_0^\top\partial_z g_0
    =
    \left(\partial_z\widehat h-\partial_z h_0\right)^\top\partial_z\widehat g
    +\partial_z h_0^\top\left(\partial_z\widehat g-\partial_z g_0\right).
\]
By Assumption~\ref{ass: min eigen}, $\norm{\widehat Q^{-1}}{op}\le c^{-1}$ on the support of
$(X,Z)$. Moreover, $\partial_z h_0$ is uniformly bounded by the derivative bounds for the DNN
class (Lemma~3.11 of \citet{wu2024sparse}), since $h_0\in\mathcal H_r$, and $\partial_z\widehat g$
is uniformly bounded by Assumption~\ref{ass: reduce form rate}. Hence
\[
    (I)\le K_3\norm{\partial_z\widehat g-\partial_z g_0}{L^2}
    +K_4\norm{\partial_z\widehat h-\partial_z h_0}{L^2},
\]
with $K_3:=c^{-1}\sup\norm{\partial_z h_0}{op}$ and $K_4:=c^{-1}\sup\norm{\partial_z\widehat g}{op}$.

Now, looking at $(II)$, by the uniform boundedness of $\partial_z g_0$ and $\partial_z h_0$,
\[
    (II)\le \widetilde K_5\norm{\widehat Q^{-1}-Q_0^{-1}}{L^2},
    \qquad \widetilde K_5<\infty.
\]
Using
\[
    \widehat Q^{-1}-Q_0^{-1}
    =
    \widehat Q^{-1}\left(Q_0-\widehat Q\right)Q_0^{-1}
\]
and
\[
    Q_0-\widehat Q
    =
    \left(\partial_z g_0-\partial_z\widehat g\right)^\top\partial_z g_0
    +
    \partial_z\widehat g^\top\left(\partial_z g_0-\partial_z\widehat g\right),
\]
the uniform boundedness of $\widehat Q^{-1}$, $Q_0^{-1}$, $\partial_z g_0$ and
$\partial_z\widehat g$ implies
\[
    \widetilde K_5\norm{\widehat Q^{-1}-Q_0^{-1}}{L^2}
    \le
    K_5\norm{\partial_z\widehat g-\partial_z g_0}{L^2}.
\]
Here, $\norm{\widehat Q^{-1}}{op}\le c^{-1}$ and $\norm{Q_0^{-1}}{op}\le c_0^{-1}$ by Assumption~\ref{ass: min eigen}, and the Jacobians are bounded by the derivative bounds discussed above and Assumption~\ref{ass: reduce form rate}.

Now combining both results,
\begin{align*}
    \norm{\widehat\epsilon-\epsilon_0}{L^2}
    \le
    R_W\Bigl(&
        \norm{\partial_p\widehat h-\partial_p h_0}{L^2}
        +K_4\norm{\partial_z\widehat h-\partial_z h_0}{L^2}\\
        &+(K_3+K_5)\norm{\partial_z\widehat g-\partial_z g_0}{L^2}
    \Bigr).
\end{align*}
Since $p$ and $z$ are subvectors of $w$, and $z$ is a subvector of the arguments $(x,z)$ of $g$,
\begin{gather*}
    \norm{\partial_p\widehat h-\partial_p h_0}{L^2},\;
    \norm{\partial_z\widehat h-\partial_z h_0}{L^2}
    \le
    \norm{\partial_w\widehat h-\partial_w h_0}{L^2},\\
    \norm{\partial_z\widehat g-\partial_z g_0}{L^2}
    \le
    \norm{\partial_w\widehat g-\partial_w g_0}{L^2}.
\end{gather*}
Hence
\[
    \norm{\widehat\epsilon-\epsilon_0}{L^2}
    \le
    R_W\left(
        (1+K_4)\norm{\partial_w\widehat h-\partial_w h_0}{L^2}
        +(K_3+K_5)\norm{\partial_w\widehat g-\partial_w g_0}{L^2}
    \right).
\]
Squaring both sides and using $(a+b)^2\le 2a^2+2b^2$ gives
\begin{equation}
    \norm{\widehat\epsilon-\epsilon_0}{L^2}^2
    \le
    2R_W^2(1+K_4)^2\norm{\partial_w\widehat h-\partial_w h_0}{L^2}^2
    +
    2R_W^2(K_3+K_5)^2\norm{\partial_w\widehat g-\partial_w g_0}{L^2}^2 .
\end{equation}
Taking expectations with respect to the training sample $\mathbb D$ and applying
Theorem~\ref{thm: grad-mise-rates-dependence} and Assumption~\ref{ass: reduce form rate}
yields the stated rates.
\end{proof} 

\section{Extra Tables of the Application}\label{app extra}
\begin{table}[htbp]
\centering
\caption{Descriptive statistics of demographic and geographic characteristics}
\label{tab:descriptive_demographics}
\begin{tabular}{lrrrrr}
\toprule
Variable & $N$ & Mean & SD & Min. & Max. \\
\midrule
INCOME   & 83 & 10.618 & 0.283 & 9.867 & 11.236 \\
INCSIGMA & 83 & 24,835.240 & 2,245.259 & 20,359.560 & 30,276.640 \\
ETHNIC   & 83 & 0.155 & 0.188 & 0.024 & 0.996 \\
EDUC     & 83 & 0.226 & 0.111 & 0.050 & 0.528 \\
NOCAR    & 83 & 0.109 & 0.128 & 0.012 & 0.551 \\
HSIZEAVG & 83 & 2.664 & 0.256 & 1.554 & 3.309 \\
HVAL150  & 83 & 0.345 & 0.241 & 0.003 & 0.917 \\
HVAL200  & 83 & 0.181 & 0.181 & 0.001 & 0.781 \\
HVALMEAN & 83 & 147.312 & 46.226 & 64.348 & 267.390 \\
SINGLE   & 83 & 0.278 & 0.066 & 0.203 & 0.593 \\
RETIRED  & 83 & 0.149 & 0.050 & 0.056 & 0.236 \\
UNEMP    & 83 & 0.181 & 0.023 & 0.140 & 0.245 \\
POVERTY  & 83 & 0.056 & 0.044 & 0.014 & 0.213 \\
WORKWOM  & 83 & 0.359 & 0.053 & 0.244 & 0.472 \\
DENSITY  & 83 & 0.00112 & 0.00099 & 0.00013 & 0.00464 \\
SINHOUSE & 83 & 0.551 & 0.211 & 0.017 & 0.822 \\
SHOPINDX & 83 & 0.742 & 0.238 & 0.000 & 0.986 \\
\bottomrule
\end{tabular}

\vspace{0.5em}
\begin{minipage}{0.90\textwidth}
\footnotesize
\textit{Notes:} Statistics are computed across the 83 stores in the
estimation sample. Demographic and geographic characteristics are
store-level and time-invariant. $N$ denotes the number of stores with
non-missing observations. INCOME is measured as the logarithm of the median income. INCSIGMA is the approximated standard deviation of income distribution. ETHNIC is measured as the share of Black and Hispanics. EDUC is the share of college graduates; NOCAR the share of households without a vehicle; HSIZEAVG is the average household size; HVAL150/HVAL200/HVALMEAN denote the share of homes valued above \$150,000/\$200,000 and the mean home value, respectively; WORKWOM the share of women employed full-time; DENSITY the trading area in square miles per capita (lower values indicate denser areas); SINHOUSE the share of detached single-family homes; SHOPINDX a composite index of shopping ability based on car ownership and single-family housing; and POVERTY the share of the population with income below \$15,000.
\end{minipage}
\end{table}

\begin{table}[H]
\centering
\caption{Nonparametric Elasticity Matrix, Uncorrected (No Direct-Z Correction)}
\label{tab:dnn_uncorrected}
\begin{tabular}{lcccc}
\toprule
& \multicolumn{4}{c}{Price product} \\
\cmidrule(lr){2-5}
Share product
& Pepsi
& Coke Classic
& Dom 
& RC \\
\midrule

Pepsi
& $ 0.328$
& $-0.208$
& $-0.130$
& $ 0.112$ \\

Coke Classic
& $-0.121$
& $-0.579$
& $ 0.148$
& $-0.152$ \\

Dom 
& $-0.296$
& $ 0.425$
& $-0.840$
& $-0.012$ \\

RC
& $-0.366$
& $ 1.109$
& $ 0.180$
& $-0.139$ \\

\bottomrule
\end{tabular}

\vspace{0.5em}
\begin{minipage}{\textwidth}
\footnotesize
\textit{Notes:} Entries report the elasticity implied by the derivative of the conditional expectation alone, $\partial \log s_{jmt}/\partial \log P_{kmt}$, evaluated at the fitted DNN, \emph{without} the direct-Z correction term $\partial_zh^\top\partial_zgQ^{-1}$ described in Theorem~\ref{thm:Id_beta}; compare with Panel A of Table~\ref{tab:price_effects_dnn_mnl}, which reports the corrected (structural) elasticities from the same fitted model. Point estimates only, no bootstrap inference. Note that Pepsi's uncorrected own-price elasticity is positive (0.328), an economically implausible sign that the direct-Z correction resolves (Table~\ref{tab:price_effects_dnn_mnl} reports $-2.375$); this is offered as illustrative evidence of the practical magnitude of the correction, not as a formal validity test of the instruments.
\end{minipage}
\end{table}

\section{Additional Monte Carlo Results}\label{app:addmc}
\subsection*{Monte Carlo results with serially dependent shocks}\label{app:mc_ar1}
Table~\ref{tab:app_avg_ar1} reproduces Table~\ref{tab:app_avg_iid} when the
shocks follow a stationary AR(1) process over weeks within each store, with autoregressive
coefficient $0.6$ and independent across stores. The results are very similar to those with
i.i.d.\ shocks; dependence mainly increases the errors at the smallest sample size.
\begin{sidewaystable}
\centering
\renewcommand{\arraystretch}{1.0}
\caption{Average elasticities (bias \% and RMSE in parentheses) and conditional error, AR(1) shocks}
\label{tab:app_avg_ar1}
\footnotesize
\setlength{\tabcolsep}{3pt}
\begin{tabular}{llrrrrrrrrr}
\toprule
 & & \multicolumn{3}{c}{Own price, $\varepsilon_{11}$} & \multicolumn{3}{c}{Cross price, $\varepsilon_{12}$} & \multicolumn{3}{c}{Conditional error} \\
\cmidrule(lr){3-5}\cmidrule(lr){6-8}\cmidrule(lr){9-11}
DGP & $M$ & Nonparametric & MNL Berry & IV log-log & Nonparametric & MNL Berry & IV log-log & Nonparametric & MNL Berry & IV log-log \\
\midrule
Log-log & 996 & -0.2 (0.038) & 9.3 (0.432) & 0.0 (0.037) & 0.0 (0.037) & -54.2 (0.272) & 0.0 (0.030) & 5.8 (0.365) & 176.6 (11.030) & 2.1 (0.132) \\
 & 4{,}980 & -0.2 (0.023) & 9.3 (0.317) & 0.0 (0.017) & 0.2 (0.021) & -54.4 (0.272) & 0.1 (0.014) & 3.3 (0.208) & 177.3 (11.072) & 1.0 (0.061) \\
 & 9{,}960 & -0.2 (0.019) & 9.4 (0.303) & 0.0 (0.012) & -0.2 (0.018) & -54.4 (0.272) & 0.0 (0.010) & 2.9 (0.183) & 177.4 (11.078) & 0.7 (0.043) \\
 & 30{,}710 & -0.2 (0.019) & 9.4 (0.288) & 0.0 (0.007) & -0.2 (0.017) & -54.4 (0.272) & 0.0 (0.006) & 2.7 (0.166) & 177.1 (11.060) & 0.4 (0.024) \\
\addlinespace[2pt]
MNL & 996 & -0.7 (0.085) & 0.0 (0.045) & -9.0 (0.244) & -1.7 (0.079) & 0.0 (0.011) & 4.6 (0.082) & 14.8 (0.838) & 13.8 (0.784) & 39.9 (2.267) \\
 & 4{,}980 & -1.1 (0.048) & 0.0 (0.021) & -9.2 (0.234) & -2.6 (0.042) & 0.0 (0.005) & 4.3 (0.044) & 12.0 (0.683) & 13.7 (0.779) & 39.7 (2.251) \\
 & 9{,}960 & -1.0 (0.043) & 0.0 (0.016) & -9.3 (0.233) & -2.5 (0.038) & 0.0 (0.004) & 4.2 (0.035) & 11.7 (0.663) & 13.7 (0.778) & 39.6 (2.249) \\
 & 30{,}710 & -1.0 (0.041) & 0.0 (0.009) & -9.3 (0.232) & -2.4 (0.034) & 0.0 (0.002) & 4.5 (0.031) & 11.5 (0.651) & 13.7 (0.777) & 39.6 (2.247) \\
\addlinespace[2pt]
Quadratic & 996 & -0.3 (0.096) & -6.8 (0.365) & -13.7 (0.748) & -2.6 (0.090) & 9.9 (0.102) & 6.9 (0.145) & 14.7 (1.878) & 21.5 (2.754) & 54.4 (6.949) \\
 & 4{,}980 & -0.4 (0.057) & -6.8 (0.359) & -13.9 (0.739) & -3.5 (0.063) & 10.0 (0.102) & 7.0 (0.092) & 13.9 (1.777) & 21.5 (2.749) & 54.3 (6.937) \\
 & 9{,}960 & -0.4 (0.052) & -6.8 (0.358) & -13.9 (0.738) & -3.7 (0.060) & 10.0 (0.101) & 6.7 (0.079) & 13.8 (1.761) & 21.5 (2.749) & 54.3 (6.936) \\
 & 30{,}710 & -0.4 (0.051) & -6.8 (0.357) & -14.0 (0.738) & -3.6 (0.057) & 9.9 (0.101) & 7.0 (0.075) & 13.7 (1.755) & 21.5 (2.749) & 54.3 (6.935) \\
\addlinespace[2pt]
Nested logit & 996 & -0.1 (0.130) & -2.2 (0.114) & -10.5 (0.417) & 0.1 (0.111) & -47.2 (0.761) & 2.7 (0.133) & 15.0 (1.322) & 28.0 (2.467) & 47.7 (4.198) \\
 & 4{,}980 & -0.5 (0.067) & -2.2 (0.091) & -10.7 (0.403) & 0.0 (0.056) & -47.2 (0.761) & 2.6 (0.072) & 11.6 (1.023) & 28.0 (2.461) & 47.4 (4.176) \\
 & 9{,}960 & -0.5 (0.059) & -2.2 (0.087) & -10.8 (0.401) & -0.1 (0.050) & -47.2 (0.761) & 2.5 (0.057) & 11.2 (0.986) & 27.9 (2.460) & 47.4 (4.174) \\
 & 30{,}710 & -0.5 (0.054) & -2.2 (0.084) & -10.8 (0.398) & 0.1 (0.047) & -47.2 (0.760) & 2.7 (0.049) & 11.0 (0.965) & 27.9 (2.459) & 47.4 (4.172) \\
\bottomrule
\end{tabular}
\par\smallskip\parbox{\linewidth}{\footnotesize\textit{Notes:} For the own- and cross-price elasticities, percentage bias, $100\,(\bar{\hat\varepsilon}-\bar\varepsilon)/\bar\varepsilon$, of the sample-average elasticity, with the RMSE (in elasticity units) in parentheses. The conditional error is $\big(\frac{1}{R}\sum_r\frac{1}{M}\sum_m\|\hat E_m^{(r)}-E_{0,m}\|_F^2\big)^{1/2}$, where $E_{0,m}=\mathbb{E}[\epsilon(X_m,P_m,\xi_m)\mid X_m,Z_m,P_m]$, reported in parentheses; the main entry is the same error relative to the size of the true elasticities (\%), $100\,\big(\sum_r\frac{1}{M}\sum_m\|\hat E_m^{(r)}-E_{0,m}\|_F^2\big)^{1/2}\big/\big(\sum_r\frac{1}{M}\sum_m\|E_{0,m}\|_F^2\big)^{1/2}$. The error of the realised elasticity against $E_0$, which no estimator that does not observe $\xi_m$ can remove, is 0.00 (Log-log), 0.78 (MNL), 1.32 (Quadratic), 1.51 (Nested logit). $R=1{,}000$ replications. \textit{MNL Berry} is the logit of \citet{berry1994estimating} estimated by 2SLS; in the log-log DGP it is applied to normalised shares.}
\end{sidewaystable}
\subsection*{Comparison with \citet{compiani2022market}}\label{app:compiani}
This appendix compares my method with the sieve estimator of \citet{compiani2022market}. I use a multinomial logit demand with $J=2$ inside goods plus an outside good, and a panel of stores and weeks whose shocks are either i.i.d.\ or AR(1) over weeks. I restrict the problem to one covariate per product, so the sieve has only two covariates; this favors the method of \citet{compiani2022market}, because the number of sieve coefficients grows exponentially with the dimension of the covariates. Results are reported for $G=83$ stores and $T\in\{12,60,120\}$ with 100 replications.

Following \citet{berry2014identification}, the method of \citet{compiani2022market} requires an index restriction on the latent utility. I consider two specifications of the utility of consumer $i$ for product $j$ in market $m$,
\[
U_{ijm}= X_{jm}+\xi_{jm}-0.3\,P_{jm}+\nu_{ijm},
\]
and
\[
U_{ijm}= 0.8\,X_{jm}+0.25\,X_{jm}^2+\xi_{jm}+\alpha_m P_{jm}+\nu_{ijm},\qquad \alpha_m=-0.3\,(1+0.25\,\eta_m^2),
\]
where $\nu_{ijm}$ is i.i.d.\ type-I extreme value, $\xi_{jm}=0.35\,(0.7\,\eta_m+\sqrt{1-0.7^2}\,e_{jm})$ with $\eta_m, e_{jm}\sim N(0,1)$, and $\eta_m$ is a latent market shock that also shifts the price coefficient in the second specification. Prices are $P_{jm}=10+0.8\,\xi_{jm}+2\,Z_{jm}+u_{jm}$, with $Z_{jm}$ the instrument. Additionally, for this section I include an oustide option since \citet{compiani2022market} requires one.

For the sieve estimator I impose $\delta_{jm}=X_{jm}+\xi_{jm}$. In the first specification the model is therefore correctly specified for \citet{compiani2022market}; in the second it is misspecified, because $X_{jm}$ enters nonlinearly and the price coefficient depends on $\eta_m$.

I compare my nonparametric estimator with an estimator based on \citet{compiani2022market}. This is a constrained sieve estimator proposed in the paper (with monotonicity and diagonal-dominance constraints), with the polynomial degree chosen by cross-validation and an infeasible version of the same estimatore whose degree is tuned using the true elasticities.

For each estimator and design I report, across replications, the median percentage bias and
the median absolute error of the average own-price elasticity, rather than the mean bias and the
RMSE used in the rest of my Monte Carlo. The reason is that the sieve estimator can produce
explosive estimates and this is also the statistic reported in \citet{compiani2022market}. The elasticity is the estimated derivative of the share multiplied by
$P_{jm}/S_{jm}$, so in markets with a small share a small error in the derivative becomes an
extreme elasticity, and in some replications the average elasticity becomes several orders of
magnitude larger than its true value. The mean bias and the RMSE then reflect these replications
and say little about the typical performance of the estimator, whereas the median does not
depend on them. To avoid hiding this instability, Table~\ref{tab:compiani_stability} reports the
share of replications with an extreme average elasticity (larger than 20 in absolute value) and
the share of markets with an extreme elasticity. My nonparametric estimator produces no extreme
estimates in any design, so for it the mean and the median give practically the same results.

Table~\ref{tab:compiani_compiani_ok} reports the results for the design that satisfies the
assumptions of \citet{compiani2022market}, in which utility is linear in the covariate and the
price coefficient is common across markets. Both estimators recover the average own-price
elasticities well, but the one proposed in this paper is more accurate: its median bias is below 1\% in absolute value and
its median absolute error falls from 0.047 to 0.028 for $\varepsilon_{11}$ between $M=996$ and
$M=9{,}960$ under i.i.d.\ shocks, while the constrained sieve estimator has a median bias of
2--4\% and a median absolute error of 0.07--0.12 that does not decline with the sample size. The
results are almost identical under AR(1) shocks, and choosing the degree of the sieve with the
true elasticities (oracle) does not improve them.

Table~\ref{tab:compiani_violation} reports the results for the design that violates these
assumptions: the covariate enters utility nonlinearly and the price coefficient varies across
markets with an unobserved shock. My estimator is unaffected: its median bias remains below
1\% in absolute value, and its median absolute error falls from 0.156 (0.136) for
$\varepsilon_{11}$ ($\varepsilon_{22}$) at $M=996$ to 0.070 (0.073) at $M=9{,}960$ under
i.i.d.\ shocks, with similar values under AR(1) shocks. The constrained sieve estimator, in
contrast, breaks down: its median bias ranges from about 500\% to more than 4{,}000\%, and its
median absolute error grows with the sample size, from about 20 at $M=996$ to more than 90 at
$M=9{,}960$. Table~\ref{tab:compiani_stability} shows that this is not driven by a few
replications. In the design that satisfies its assumptions, the sieve estimator produces an
extreme average elasticity in at most 4\% of the replications and no extreme market-level
elasticities. In the design that violates them, its average elasticity is extreme in 71--81\%
of the replications at $M=996$ and in 98--100\% at the larger sample sizes, and 5--6\% of the
markets have an extreme elasticity. This happens even when the degree of the sieve is chosen
with the true elasticities, so the problem is the misspecification of the model, not the choice
of the tuning parameter.

\begin{table}[H]
\centering
\footnotesize
\setlength{\tabcolsep}{4pt}
\caption{Comparison with Compiani (2022): design satisfying the Compiani assumptions. Average own-price elasticities, median percentage bias (median absolute error).}
\label{tab:compiani_compiani_ok}
\resizebox{\linewidth}{!}{%
\begin{tabular}{lcccccc}
\toprule
Method & \multicolumn{2}{c}{$M=996$} & \multicolumn{2}{c}{$M=4,980$} & \multicolumn{2}{c}{$M=9,960$} \\
\cmidrule(lr){2-3} \cmidrule(lr){4-5} \cmidrule(lr){6-7}
 & $\varepsilon_{11}$ & $\varepsilon_{22}$ & $\varepsilon_{11}$ & $\varepsilon_{22}$ & $\varepsilon_{11}$ & $\varepsilon_{22}$ \\
\midrule
\multicolumn{7}{l}{\textit{i.i.d.\ shocks}} \\
Nonparametric & -0.4 (0.047) & -0.7 (0.039) & -0.7 (0.032) & -0.5 (0.020) & -0.7 (0.028) & -0.8 (0.030) \\
Compiani (constrained, CV degree) & 2.5 (0.075) & 2.4 (0.078) & 3.6 (0.101) & 3.7 (0.109) & 3.7 (0.104) & 3.5 (0.099) \\
Compiani (constrained, oracle degree) & 3.3 (0.097) & 2.9 (0.087) & 3.6 (0.102) & 3.9 (0.109) & 3.7 (0.105) & 3.5 (0.100) \\
\midrule
\multicolumn{7}{l}{\textit{AR(1) shocks}} \\
Nonparametric & -0.8 (0.054) & 0.0 (0.041) & -0.5 (0.029) & -0.3 (0.036) & -0.3 (0.023) & -0.8 (0.028) \\
Compiani (constrained, CV degree) & 2.3 (0.092) & 1.8 (0.071) & 3.5 (0.099) & 4.1 (0.117) & 3.4 (0.096) & 3.6 (0.102) \\
Compiani (constrained, oracle degree) & 3.3 (0.105) & 2.5 (0.079) & 3.5 (0.099) & 4.3 (0.119) & 3.4 (0.096) & 3.6 (0.103) \\
\bottomrule
\end{tabular}%
}
\par\vspace{2pt}
\parbox{\linewidth}{\scriptsize \textit{Notes:} 100 replications per cell. Cells report the median percentage bias and, in parentheses, the median absolute error of the average own-price elasticity of each good over the simulated markets, relative to its true value; both statistics are medians across replications, so a few exploding replications do not drive them. All estimators are fitted and evaluated on the same markets, as in the main experiments. Replications in which the constrained estimator fails are excluded. The oracle versions choose the tuning parameters using the true elasticities and are not feasible.}
\end{table}

\begin{table}[H]
\centering
\footnotesize
\setlength{\tabcolsep}{4pt}
\caption{Comparison with Compiani (2022): design with violation of the Compiani assumptions. Average own-price elasticities, median percentage bias (median absolute error).}
\label{tab:compiani_violation}
\resizebox{\linewidth}{!}{%
\begin{tabular}{lcccccc}
\toprule
Method & \multicolumn{2}{c}{$M=996$} & \multicolumn{2}{c}{$M=4,980$} & \multicolumn{2}{c}{$M=9,960$} \\
\cmidrule(lr){2-3} \cmidrule(lr){4-5} \cmidrule(lr){6-7}
 & $\varepsilon_{11}$ & $\varepsilon_{22}$ & $\varepsilon_{11}$ & $\varepsilon_{22}$ & $\varepsilon_{11}$ & $\varepsilon_{22}$ \\
\midrule
\multicolumn{7}{l}{\textit{i.i.d.\ shocks}} \\
Nonparametric & 0.8 (0.156) & -1.0 (0.136) & -1.0 (0.067) & -0.5 (0.067) & -0.7 (0.070) & 0.1 (0.073) \\
Compiani (constrained, CV degree) & 662.8 (26.309) & 609.5 (21.807) & 2471.7 (89.472) & 2717.0 (98.706) & 4011.3 (154.897) & 2660.8 (96.250) \\
Compiani (constrained, oracle degree) & 671.8 (24.093) & 543.6 (19.782) & 2019.9 (73.335) & 2357.1 (85.431) & 3802.2 (137.003) & 2554.6 (93.153) \\
\midrule
\multicolumn{7}{l}{\textit{AR(1) shocks}} \\
Nonparametric & 0.4 (0.183) & 0.0 (0.160) & -0.4 (0.063) & 0.0 (0.082) & -0.4 (0.062) & -0.8 (0.066) \\
Compiani (constrained, CV degree) & 738.2 (30.180) & 602.2 (21.646) & 2197.5 (79.367) & 2498.7 (106.312) & 4507.6 (163.722) & 3405.0 (123.399) \\
Compiani (constrained, oracle degree) & 517.0 (18.797) & 553.3 (20.258) & 2053.4 (74.029) & 1860.4 (67.227) & 4224.4 (152.125) & 3050.5 (110.009) \\
\bottomrule
\end{tabular}%
}
\par\vspace{2pt}
\parbox{\linewidth}{\scriptsize \textit{Notes:} 100 replications per cell. Cells report the median percentage bias and, in parentheses, the median absolute error of the average own-price elasticity of each good over the simulated markets, relative to its true value; both statistics are medians across replications, so a few exploding replications do not drive them. All estimators are fitted and evaluated on the same markets, as in the main experiments. Replications in which the constrained estimator fails are excluded. The oracle versions choose the tuning parameters using the true elasticities and are not feasible.}
\end{table}

\begin{table}[H]
\centering
\footnotesize
\setlength{\tabcolsep}{4pt}
\caption{Comparison with Compiani (2022): instability of the estimates. Percentage of replications with an extreme average elasticity (percentage of markets with an extreme elasticity).}
\label{tab:compiani_stability}
\resizebox{\linewidth}{!}{%
\begin{tabular}{lcccccc}
\toprule
Method & \multicolumn{3}{c}{i.i.d.\ shocks} & \multicolumn{3}{c}{AR(1) shocks} \\
\cmidrule(lr){2-4} \cmidrule(lr){5-7}
 & $M=996$ & $M=4,980$ & $M=9,960$ & $M=996$ & $M=4,980$ & $M=9,960$ \\
\midrule
\multicolumn{7}{l}{\textit{Design satisfying the Compiani assumptions}} \\
Nonparametric & 0 (0.0) & 0 (0.0) & 0 (0.0) & 0 (0.0) & 0 (0.0) & 0 (0.0) \\
Compiani (constrained, CV degree) & 4 (0.0) & 0 (0.0) & 0 (0.0) & 2 (0.0) & 0 (0.0) & 0 (0.0) \\
Compiani (constrained, oracle degree) & 0 (0.0) & 0 (0.0) & 0 (0.0) & 1 (0.0) & 0 (0.0) & 0 (0.0) \\
\midrule
\multicolumn{7}{l}{\textit{Design with violation of the Compiani assumptions}} \\
Nonparametric & 0 (0.0) & 0 (0.0) & 0 (0.0) & 0 (0.0) & 0 (0.0) & 0 (0.0) \\
Compiani (constrained, CV degree) & 81 (6.3) & 99 (6.1) & 100 (5.5) & 78 (6.5) & 99 (6.2) & 99 (5.5) \\
Compiani (constrained, oracle degree) & 76 (6.1) & 99 (5.6) & 100 (5.4) & 71 (6.2) & 98 (5.7) & 99 (5.4) \\
\bottomrule
\end{tabular}%
}
\par\vspace{2pt}
\parbox{\linewidth}{\scriptsize \textit{Notes:} 100 replications per cell. A replication is unstable if the absolute value of the average own-price elasticity of either good exceeds 20; a market is extreme if the absolute value of the estimated own-price elasticity of either good exceeds 20. All replications, including the unstable ones, enter the statistics of the previous tables.}
\end{table}

\subsection*{Coverage of the bootstrap confidence intervals}\label{app:coverage}

In this section I provide simulation evidence that a block bootstrap gives reasonable confidence intervals for my estimator. A full theory of inference for this setting is outside the scope of this paper. The experiment uses the linear multinomial logit design of the main Monte Carlo ($G=83$ stores, $J=4$ products and $K=12$ covariates) with AR(1) shocks over weeks within each store, $T\in\{12,60\}$ weeks (that is, $M=996$ and $M=4{,}980$ markets), 100 Monte Carlo replications and 99 bootstrap replications per panel. The target is the population average own-price elasticity of product 1, $-2.4913$, computed once from a very large simulation, and I measure how often the bootstrap interval contains it.

Because shocks are dependent over weeks within a store but independent across stores, the blocks of the bootstrap are the stores. Each bootstrap sample draws $G=83$ stores with replacement from the original panel and keeps all the weeks of every drawn store, so the within-store dependence is preserved and the bootstrap sample has the same number of markets as the original one. On each bootstrap sample I repeat the whole procedure with the same training rule (first stage, correction matrix and network), and the 95\% confidence interval is the percentile interval formed by the 2.5th and 97.5th percentiles of the 99 bootstrap estimates.

Table~\ref{tab:coverage} reports the results. The bootstrap measures the sampling variability of the estimator well: the mean bootstrap standard error is close to the standard deviation of the estimates across Monte Carlo replications, and slightly above it (by about 7\% at both sample sizes). Both fall by roughly half when the number of markets goes from $996$ to $4{,}980$, and the width of the interval shrinks from 0.36 to 0.18. Coverage is close to the nominal level, 0.94 and 0.92, and in both cases the Clopper--Pearson interval for the coverage rate contains 0.95. The small shortfall comes from bias, which the bootstrap does not capture: the bias is about 0.4 standard deviations of the estimator at $M=996$ and 0.6 at $M=4{,}980$, because it falls more slowly than the standard deviation as the sample grows. Coverage of the in-sample average elasticity, which varies with the realized prices, is slightly higher (0.96 and 0.94).

\begin{table}[htbp]
\centering
\footnotesize
\caption{Coverage of the store-cluster bootstrap confidence interval for the average own-price elasticity of product 1 (AR(1) shocks).}
\label{tab:coverage}
\begin{tabular}{rcccccc}
\toprule
$M$ & Bias & Emp.\ SD & Boot.\ SE & CI width & Coverage & 95\% CI for coverage \\
\midrule
996     & 0.0355 & 0.0895 & 0.0955 & 0.360 & 0.94 & [0.874, 0.978] \\
4{,}980 & 0.0257 & 0.0436 & 0.0468 & 0.177 & 0.92 & [0.848, 0.965] \\
\bottomrule
\end{tabular}
\par\vspace{2pt}
\parbox{\linewidth}{\scriptsize \textit{Notes:} 100 panels per row, 99 bootstrap resamples of whole stores per panel, nominal level 95\%. Bias is the mean estimate minus the population value of the average own-price elasticity of product 1 ($-2.4913$, computed from 830{,}000 simulated markets). Emp.\ SD is the standard deviation of the estimates across the 100 panels; Boot.\ SE is the mean bootstrap standard error. Coverage is the share of intervals that contain the population value; the last column is the Clopper--Pearson interval for that share.}
\end{table}
\section{Implementation}\label{app:implementation}

The same estimator is used in the Monte Carlo experiments and in the empirical application. This section describes its implementation.

 For each product $j$ I regress the price on the excluded instruments $Z$ and the exogenous covariates $X$ by ordinary least squares, and collect the coefficients on $Z$ in the $J\times D_Z$ matrix $B$. In the application the dependent variable is the log price, the regression includes store fixed effects, and the instruments are the product's wholesale cost and the average log price of the same product in the other stores in the same week. The correction matrix is $\Gamma=(BB^\top)^{-1}B$.

 The outcome is the vector of log market shares, standardized product by product, and the inputs are prices, instruments and covariates, each standardized and clipped at $\pm6$ standard deviations. The network has two hidden layers with a shifted softplus activation, $\mathrm{softplus}(x)-\log 2$, which is smooth, so the derivatives with respect to the inputs needed for the elasticities exist everywhere, and equals zero at zero. In the application the output layer also includes a store effect for each product (a store embedding with a small $\ell_2$ penalty), playing the role of store fixed effects. The loss is the mean squared error plus an $\ell_1$ penalty on all weights and biases, minimized with Adam at a constant learning rate on mini-batches of 256 markets, reshuffled every epoch. The network obtained after the last step is kept.

 The hidden-layer sizes, the learning rate and the $\ell_1$ penalty are chosen in the application by cross-validation over a grid of 54 combinations ($16$, $32$ or $64$ units per layer, learning rate $2\times10^{-4}$ or $2\times10^{-3}$, penalty $10^{-5}$, $10^{-4}$ or $10^{-3}$). The folds are four blocks of consecutive weeks, and the four weeks on either side of the validation block are dropped from the training sample so that serially correlated shocks do not leak across folds. The Monte Carlo uses the combination selected in the application without re-tuning, so the simulations evaluate exactly the estimator used with the data.

 The derivatives of each output with respect to the price and instrument inputs, $H_P$ and $H_Z$, are computed by automatic differentiation at every market, after undoing the standardization of inputs and outputs. The structural derivative is $H_P+G H_Z$; with log prices as inputs (application) it is directly the matrix of elasticities, and with price levels (Monte Carlo) it is multiplied by the price. Reported elasticities are averages over markets.

The Monte Carlo and the application differ only in three respects: the Monte Carlo uses price levels rather than log prices as inputs, has no store effects (its data have no stores with persistent differences), and trains for a fixed 2,400 steps at every sample size, whereas the application train for 80 epochs (9,600 steps in the main application).

\end{appendix}

\bibliographystyle{econsoc}
\bibliography{citation}

@book{hoderlein2014nonparametric,
  title={Nonparametric estimation of demand elasticities using panel data},
  author={Hoderlein, Stefan and Shum, Matthew},
  year={2014},
  publisher={Boston College, Department of Economics}
}

@article{chernozhukov2015nonparametric,
  title={Nonparametric identification in panels using quantiles},
  author={Chernozhukov, Victor and Fernandez-Val, Ivan and Hoderlein, Stefan and Holzmann, Hajo and Newey, Whitney},
  journal={Journal of Econometrics},
  volume={188},
  number={2},
  pages={378--392},
  year={2015},
  publisher={Elsevier}
}

@techreport{borusyak2026nonparametric,
  title={Nonparametric identification of demand without exogenous product characteristics},
  author={Borusyak, Kirill and Chen, Jiafeng and Hull, Peter and Lei, Lihua},
  year={2026},
  institution={National Bureau of Economic Research}
}

@article{kasy2011identification,
  title={Identification in triangular systems using control functions},
  author={Kasy, Maximilian},
  journal={Econometric Theory},
  volume={27},
  number={3},
  pages={663--671},
  year={2011},
  publisher={Cambridge University Press}
}

@article{berry2014identification,
  title={Identification in differentiated products markets using market level data},
  author={Berry, Steven T and Haile, Philip A},
  journal={Econometrica},
  volume={82},
  number={5},
  pages={1749--1797},
  year={2014},
  publisher={Wiley Online Library}
}

@article{berry2024nonparametric,
  title={Nonparametric identification of differentiated products demand using micro data},
  author={Berry, Steven T and Haile, Philip A},
  journal={Econometrica},
  volume={92},
  number={4},
  pages={1135--1162},
  year={2024},
  publisher={Wiley Online Library}
}

@article{compiani2022market,
  title={Market counterfactuals and the specification of multiproduct demand: A nonparametric approach},
  author={Compiani, Giovanni},
  journal={Quantitative Economics},
  volume={13},
  number={2},
  pages={545--591},
  year={2022},
  publisher={Wiley Online Library}
}

@article{nevo2001measuring,
  title={Measuring market power in the ready-to-eat cereal industry},
  author={Nevo, Aviv},
  journal={Econometrica},
  volume={69},
  number={2},
  pages={307--342},
  year={2001},
  publisher={Wiley Online Library}
}

@article{wang2024scalable,
  title={Scalable Just-in-Time Price Elasticity Estimation},
  author={Wang, Jingbo and Huang, Yufeng},
  journal={Available at SSRN 3557359},
  year={2024}
}

@article{imbens2009identification,
  title={Identification and estimation of triangular simultaneous equations models without additivity},
  author={Imbens, Guido W and Newey, Whitney K},
  journal={Econometrica},
  volume={77},
  number={5},
  pages={1481--1512},
  year={2009},
  publisher={Wiley Online Library}
}

@article{altonji2005cross,
  title={Cross section and panel data estimators for nonseparable models with endogenous regressors},
  author={Altonji, Joseph G and Matzkin, Rosa L},
  journal={Econometrica},
  volume={73},
  number={4},
  pages={1053--1102},
  year={2005},
  publisher={Wiley Online Library}
}

@article{hoderlein2009identification,
  title={Identification and estimation of local average derivatives in non-separable models without monotonicity},
  author={Hoderlein, Stefan and Mammen, Enno},
  journal={The Econometrics Journal},
  volume={12},
  number={1},
  pages={1--25},
  year={2009},
  publisher={Oxford University Press Oxford, UK}
}

@article{wu2024sparse,
  title={Sparse deep neural networks for nonparametric estimation in high-dimensional sparse regression},
  author={Wu, Dongya and Li, Xin},
  journal={arXiv preprint arXiv:2406.18137},
  year={2024}
}

@misc{chernozhukov2018double,
  title={Double/debiased machine learning for treatment and structural parameters},
  author={Chernozhukov, Victor and Chetverikov, Denis and Demirer, Mert and Duflo, Esther and Hansen, Christian and Newey, Whitney and Robins, James},
  year={2018},
  publisher={Oxford University Press Oxford, UK}
}

@article{chernozhukov2022locally,
  title={Locally robust semiparametric estimation},
  author={Chernozhukov, Victor and Escanciano, Juan Carlos and Ichimura, Hidehiko and Newey, Whitney K and Robins, James M},
  journal={Econometrica},
  volume={90},
  number={4},
  pages={1501--1535},
  year={2022},
  publisher={Wiley Online Library}
}

@article{hoderlein2007identification,
  title={Identification of marginal effects in nonseparable models without monotonicity},
  author={Hoderlein, Stefan and Mammen, Enno},
  journal={Econometrica},
  volume={75},
  number={5},
  pages={1513--1518},
  year={2007},
  publisher={Wiley Online Library}
}

@article{powell1989semiparametric,
  title={Semiparametric estimation of index coefficients},
  author={Powell, James L and Stock, James H and Stoker, Thomas M},
  journal={Econometrica: Journal of the Econometric Society},
  pages={1403--1430},
  year={1989},
  publisher={JSTOR}
}

@article{newey1999nonparametric,
  title={Nonparametric estimation of triangular simultaneous equations models},
  author={Newey, Whitney K and Powell, James L and Vella, Francis},
  journal={Econometrica},
  volume={67},
  number={3},
  pages={565--603},
  year={1999},
  publisher={Wiley Online Library}
}

@techreport{chesher2001quantile,
  title={Quantile driven identification of structural derivatives},
  author={Chesher, Andrew},
  year={2001},
  institution={cemmap working paper}
}

@article{chesher2003identification,
  title={Identification in nonseparable models},
  author={Chesher, Andrew},
  journal={Econometrica},
  volume={71},
  number={5},
  pages={1405--1441},
  year={2003},
  publisher={Wiley Online Library}
}

@misc{bonhomme2026higherorderneymanorthogonalitymomentcondition,
      title={Higher-Order Neyman Orthogonality in Moment-Condition Models}, 
      author={Stéphane Bonhomme and Koen Jochmans and Whitney K. Newey and Martin Weidner},
      year={2026},
      eprint={2605.10842},
      archivePrefix={arXiv},
      primaryClass={econ.EM},
      url={https://arxiv.org/abs/2605.10842}, 
}

@article{mitnik2020intergenerational,
  title={The intergenerational elasticity of what? The case for redefining the workhorse measure of economic mobility},
  author={Mitnik, Pablo A and Grusky, David B},
  journal={Sociological Methodology},
  volume={50},
  number={1},
  pages={47--95},
  year={2020},
  publisher={SAGE Publications Sage CA: Los Angeles, CA}
}

@article{munroe2026heterogeneous,
  title={Heterogeneous Elasticities, Aggregation, and Retransformation Bias},
  author={Munroe, Ellen and Newton, Alexander and Shah, Meet},
  journal={arXiv preprint arXiv:2603.12536},
  year={2026}
}

@article{miller2021oligopolistic,
  title={Oligopolistic price leadership and mergers: The United States beer industry},
  author={Miller, Nathan H and Sheu, Gloria and Weinberg, Matthew C},
  journal={American Economic Review},
  volume={111},
  number={10},
  pages={3123--3159},
  year={2021},
  publisher={American Economic Association 2014 Broadway, Suite 305, Nashville, TN 37203}
}

@incollection{hausman1996valuation,
  title={Valuation of new goods under perfect and imperfect competition},
  author={Hausman, Jerry A},
  booktitle={The economics of new goods},
  pages={207--248},
  year={1996},
  publisher={University of Chicago Press}
}

@article{berry1994estimating,
  title={Estimating discrete-choice models of product differentiation},
  author={Berry, Steven T},
  journal={The Rand journal of economics},
  pages={242--262},
  year={1994},
  publisher={JSTOR}
}

@incollection{blundell2003endogeneity,
  author    = {Blundell, Richard and Powell, James L.},
  title     = {Endogeneity in Nonparametric and Semiparametric Regression Models},
  booktitle = {Advances in Economics and Econometrics: Theory and Applications, Eighth World Congress},
  editor    = {Dewatripont, Mathias and Hansen, Lars Peter and Turnovsky, Stephen J.},
  volume    = {2},
  pages     = {312--357},
  publisher = {Cambridge University Press},
  address   = {Cambridge},
  year      = {2003}
}

@article{florens2008identification,
  author  = {Florens, Jean-Pierre and Heckman, James J. and Meghir, Costas and Vytlacil, Edward},
  title   = {Identification of Treatment Effects Using Control Functions in Models With Continuous, Endogenous Treatment and Heterogeneous Effects},
  journal = {Econometrica},
  volume  = {76},
  number  = {5},
  pages   = {1191--1206},
  year    = {2008}
}

@article{ber1979random,
 title                = {Random walks with stationary increments and renewal theory},
 author               = {Berbee, Henri},
 journal            = {Number 112 in Math. Centre Tracts. Matematisch Centrum, Amsterdam},
 year                 = {1979},
}

@article{newey2003instrumental,
  title={Instrumental variable estimation of nonparametric models},
  author={Newey, Whitney K and Powell, James L},
  journal={Econometrica},
  volume={71},
  number={5},
  pages={1565--1578},
  year={2003},
  publisher={Wiley Online Library}
}

@article{peltzman2000prices,
  title={Prices rise faster than they fall},
  author={Peltzman, Sam},
  journal={Journal of political economy},
  volume={108},
  number={3},
  pages={466--502},
  year={2000},
  publisher={The University of Chicago Press}
}

@incollection{fong2010private,
  title={Private label vs. national brand price sensitivity: Evaluating non-experimental identification strategies},
  author={Fong, Nathan M and Simester, Duncan I and Anderson, Eric T},
  booktitle={MIT Working Paper},
  year={2010}
}

@article{chen2023efficient,
  title={Efficient estimation of average derivatives in NPIV models: Simulation comparisons of neural network estimators},
  author={Chen, Jiafeng and Chen, Xiaohong and Tamer, Elie},
  journal={Journal of Econometrics},
  volume={235},
  number={2},
  pages={1848--1875},
  year={2023},
  publisher={Elsevier}
}

@article{KLEIN2010154,
title = {Estimating a class of triangular simultaneous equations models without exclusion restrictions},
journal = {Journal of Econometrics},
volume = {154},
number = {2},
pages = {154-164},
year = {2010},
issn = {0304-4076},
doi = {https://doi.org/10.1016/j.jeconom.2009.05.005},
url = {https://www.sciencedirect.com/science/article/pii/S0304407609001675},
author = {Roger Klein and Francis Vella}
}

\end{document}